\documentclass[11pt,a4paper]{article}

\usepackage[T1]{fontenc}
\usepackage{lmodern}
\usepackage[margin=27mm]{geometry}
\usepackage{amsmath,amssymb,amsthm}
\usepackage{booktabs}
\usepackage{microtype}
\usepackage{needspace}
\usepackage[hidelinks]{hyperref}
\usepackage[nameinlink,noabbrev]{cleveref}
\usepackage{tikz}
\usepackage{authblk}
\usetikzlibrary{backgrounds}

\newtheorem{theorem}{Theorem}[section]
\newtheorem{lemma}[theorem]{Lemma}

\theoremstyle{definition}

\theoremstyle{remark}

\DeclareMathOperator{\SW}{SW}

\DeclareMathOperator{\NE}{NE}
\newcommand{\OPT}{\operatorname{OPT}}
\newcommand{\PoS}{\operatorname{PoS}}

\newcommand{\one}{\mathbf 1}

\title{Almost Tight Bounds for the Price of Stability\\of Some Simple Fractional Hedonic Games}
\author{Vittorio Bilò}
\affil{Dipartimento di Matematica e Fisica ``Ennio De Giorgi''\\ Università del Salento, Italy}
\date{}

\begin{document}
\maketitle

\begin{abstract}
We study the price of stability (PoS) of simple fractional hedonic games.
Players form coalitions, and each player's utility is the fraction of
members of their coalition who are their friends. Friendships are
symmetric and are represented by an undirected, unweighted graph.
The PoS is the ratio of the maximum social welfare to the maximum
social welfare of a Nash-stable partition.
For both bipartite and triangle-free graphs, we show that the
worst-case PoS lies between $3832/3801\approx 1.00816$ and
$120/119\approx 1.00840$. The previous lower bound for both classes
was $400/399$, and the previous upper bounds were $6(3-2\sqrt{2})$
and $18/7$, respectively.
For general graphs, the earlier bounds of $1+\sqrt{6}/2\approx 2.225$
and $n-1$ left open the conjecture that the PoS is bounded by a
constant. We disprove this conjecture by constructing a family of
$n$-vertex graphs with PoS $\Omega(n)$. Concurrent work establishes
the same asymptotic result using a different construction.
Finally, we exhibit a game on a bipartite graph in which a particular
initial partition forces a cycle of strict unilateral improvements. Thus weak acyclicity can fail even on bipartite graphs.
\end{abstract}

\section{Introduction}

Coalition formation games are a central topic in computational social
choice and algorithmic game theory~\cite{azizsavani2016}. An outcome
is a partition of the players into coalitions. Players have preferences
over these outcomes, and stability notions specify which deviations
from a partition are allowed. We use the terms \emph{outcome} and
\emph{partition} interchangeably.

In \emph{hedonic games}~\cite{banerjee2001,bogomolnaia2002,dreze1980}, each player's preferences depend only on the coalition they belong to. This reduces the number of alternatives that a player needs to rank from the $n$th Bell number $B(n)$, the number of partitions of an $n$-element set, to $2^{n-1}$, the number of coalitions that contain that player.
In \emph{additively separable hedonic games}~\cite{aziz2013,bogomolnaia2002}, a player's preferences can be represented by just $n-1$ values as follows. Player $i$ gets a value $w_{ij}$ when sharing a coalition with player $j$ and obtains utility $\sum_{j\in C\setminus\{i\}}w_{ij}$ for being in a coalition $C$. In \emph{fractional hedonic games}~\cite{aziz2019}, this sum is further divided by the size of $C$.

In this work, we consider \emph{simple fractional hedonic games}~\cite{aziz2019,bilo2018}, in which $w_{ij}=w_{ji}\in\{0,1\}$.
An instance can therefore be specified by an undirected, unweighted graph
$G=(V,E)$ on $n$ vertices, with $\{i,j\}\in E$ exactly when $w_{ij}=1$.
We focus on \emph{Nash stability}~\cite{bilo2018,bogomolnaia2002}.
A partition is Nash stable if no player can strictly improve their utility
by unilaterally joining another coalition or forming a singleton.
The \emph{grand coalition} is always Nash stable. The only possible
deviation is to form a singleton, which gives utility zero, and all
utilities are non-negative. Even on bipartite graphs, however,
best-response dynamics can cycle~\cite[Theorem~13]{bilo2018}. This
rules out the finite improvement property, which in finite games
is equivalent to the existence of a generalized ordinal
potential~\cite[Lemma~2.5]{monderer1996}.

The \emph{price of stability} (PoS) is the ratio of the maximum social
welfare to the maximum welfare of a Nash-stable
partition~\cite{anshelevich2008,bilo2018}. Social welfare is the sum of
the players' utilities. A potential can help bound this ratio by providing
a Nash equilibrium whose welfare can be compared with the
optimum~\cite{anshelevich2008}. The absence of a generalized ordinal
potential in some simple fractional hedonic games precludes a direct
application of this method to the entire class.

For general graphs, Bilò et al.~\cite{bilo2018} gave an upper bound
of $n-1$, while Kaklamanis et al.~\cite{kaklamanis2021} gave a lower
bound of $1+\sqrt{6}/2$ and conjectured a constant upper bound.
Bilò et al.~\cite{bilo2018} also gave upper bounds of $6(3-2\sqrt{2})$
for bipartite graphs and $18/7$ for triangle-free graphs, and a lower
bound of $400/399$ that applies to both classes.

\medskip
\noindent\textbf{Our Contributions and Techniques.}
We show that weak acyclicity~\cite{fabrikant2013} can fail even in simple
fractional hedonic games on bipartite graphs. A game is weakly acyclic
if every initial partition admits a finite sequence of strict unilateral
improvements leading to a Nash-stable partition. In our example, every
partition along a cycle admits exactly one strictly improving unilateral
deviation. Hence no sequence of such deviations from any partition on
the cycle can reach a Nash-stable partition.

For general graphs, we disprove the conjecture of Kaklamanis
et al.~\cite{kaklamanis2021} that the price of stability is bounded by
a constant. We construct a family of graphs in which the grand
coalition is the unique Nash-stable partition. Its welfare is $O(1)$,
whereas the optimal welfare is $\Omega(n)$. Together with the upper
bound of $n-1$~\cite{bilo2018}, this gives a worst-case price of
stability of $\Theta(n)$. Concurrent work by Hanaka et
al.~\cite{hanaka2026} establishes the same order of growth.

For triangle-free graphs we prove an upper bound of
$120/119\approx 1.00840$, and for bipartite graphs we prove an asymptotic
lower bound of $3832/3801\approx 1.00816$. Since every bipartite graph
is triangle-free, both bounds apply to the worst-case price of
stability of each class.

The upper bound proceeds in three steps. First, we show that every
triangle-free graph admits a welfare-maximizing partition $\pi^*$ whose
coalitions induce complete bipartite graphs or singletons. Second, we
consider the family $\mathcal{F}$ consisting of singletons, stars,
and the complete bipartite graphs $K_{2,3}$, $K_{2,5}$, and $K_{4,5}$.
We show that every welfare-maximizing partition among those whose
coalitions induce graphs in $\mathcal{F}$ is Nash stable. Third, we show how to tile each coalition in $\pi^*$ with graphs
from $\mathcal{F}$ so as to retain at least a $119/120$ fraction of its
welfare. Thus a welfare-maximizing partition over $\mathcal{F}$ is
Nash stable and achieves at least $119/120$ of the optimal welfare.

For the bipartite lower bound, we start from a graph admitting a
\emph{reference partition} whose coalitions induce copies of $K_{3,4}$
and $K_{1,2}$. We use the probabilistic method to add edges so that
any two designated triples of left vertices have at most two common
neighbours and every sufficiently large collection of triples reaches
almost all non-pendant right vertices. These properties let us bound the
welfare of every Nash-stable partition by summing coalition deficits
relative to a fixed welfare benchmark. Comparing this bound with the
welfare of the reference partition gives the claimed ratio.

\medskip
\noindent\textbf{Related Work and Comparison.} We first discuss prior bounds on the price of stability and then relate our techniques to work on welfare maximization and convergence.

\smallskip
\noindent\textbf{Price of Stability.}
Bil\`o et al.~\cite[Theorem~12]{bilo2018} showed that every
welfare-maximizing partition on a tree is Nash stable. Their earlier
work showed that, on triangle-free graphs, every partition maximizing
welfare among partitions into induced stars and singletons is Nash
stable~\cite[Lemma~3]{bilo2015}. Our upper bound
extends the latter argument to $\mathcal{F}$, which permits partitions
of higher welfare. Bil\`o et al.~\cite{bilo2018} also gave polynomial-time
algorithms that find Nash-stable partitions with welfare within factors
$18/7$ and $2$ of the optimum on triangle-free and bipartite graphs,
respectively. Our improved guarantee for both classes is only existential.

Kaklamanis et al.~\cite{kaklamanis2021} extended the price-of-stability
bound of one from trees to graphs of girth at least five. The graphs
in our bipartite lower-bound construction have girth four. Hence the
worst-case price of stability on graphs of girth four lies between
$3832/3801$ and $120/119$. Our general-graph construction gives a
linear worst-case price of stability on graphs of girth three.

\smallskip
\noindent\textbf{Social Welfare Optimization.}
Aziz et al.~\cite{aziz2015} proved that maximizing utilitarian welfare
is NP-hard in simple fractional hedonic games and gave a
polynomial-time $2$-approximation based on a maximum-cardinality
matching. Hanaka et al.~\cite{hanaka2025} gave polynomial-time
algorithms for utilitarian welfare maximization on block
graphs and on graphs of bounded treewidth. On block graphs,
they use welfare-preserving splits to obtain an optimal partition into
cliques and stars, which underlies their dynamic program. Our biclique
decomposition for triangle-free graphs also relies on
welfare-preserving splits. For weighted graphs of bounded treewidth,
Hanaka et al.\ gave pseudopolynomial algorithms and proved weak
NP-hardness for egalitarian welfare maximization.
Bazgan et al.~\cite{bazgan2025} proved NP-hardness on dense bipartite
graphs for the objective $\sum_C |E(G[C])|/|C|$, which is half the
utilitarian welfare in our model. By our structural result, every
bipartite graph admits a welfare-maximizing partition into bicliques
and singletons. Finding such a partition from the input graph is
therefore NP-hard even for bipartite graphs.

\smallskip
\noindent\textbf{Convergence of Dynamics.}
Brandt et al.~\cite{brandt2023} studied individual-stability dynamics,
in which a player can move only if the move strictly improves their
utility and makes no member of the destination coalition worse off.
In simple fractional hedonic games, every maximal sequence
of these moves from the singleton partition reaches individual
stability in $O(n^2)$ deviations. In a recent preprint,
Graham~\cite[Theorem~1]{graham2026} proves that, from an arbitrary
initial partition, every sequence of individually stable moves has
length less than $n^3$. These convergence results require the consent of the
destination coalition.

Carosi et al.~\cite{carosi2019} studied
local-core deviations, in which at least two players who induce a
clique form a new coalition and each strictly improves their utility.
They showed that every maximal sequence of these deviations, from
any initial partition, reaches a local-core-stable partition.
Fanelli et al.~\cite{fanelli2025} study relaxations of core stability
that bound the size of a blocking coalition or impose a minimum
multiplicative gain for each of its members.
Zech and Bullinger~\cite{zech2026} gave meta-theorems for several
classes of cardinal hedonic games. Under their hypotheses, an instance
with unavoidable cycling yields hardness of deciding whether some
deviation sequence from a given initial partition can reach stability.
They give a separate criterion for hardness of deciding whether
every maximal sequence reaches stability.

\smallskip
\noindent\textbf{Modified Simple Fractional Hedonic Games.}
In the modified model of simple fractional hedonic games, the utility of player $i$ in a coalition $C$
with $|C|\geq 2$ is
$\sum_{j\in C\setminus\{i\}}w_{ij}/(|C|-1)$, and a singleton gives
utility zero. Kaklamanis et al.~\cite{kaklamanis2021} showed that the
price of stability is one on every unweighted graph. Monaco
et al.~\cite{monaco2020} gave a polynomial-time algorithm for
computing a welfare-maximizing partition that is also strong Nash
stable, meaning that no group of players can jointly deviate so
that every member of the group strictly improves their utility.

\medskip
\noindent\textbf{Concurrent Work.} Hanaka, Ikeyama, and Ono~\cite{hanaka2026}
also establish that the worst-case price of stability of simple
symmetric fractional hedonic games is $\Theta(n)$. For every graph
$G$ with $n\ge 4$ vertices and at least one edge, they prove
$\PoS(G)\le \min\{n/4,\tau(G)\}$, where $\tau(G)$ denotes the
minimum size of a vertex cover of $G$. They also construct an infinite
family of $2$-trees of pathwidth two with $\PoS(G)>(n-4)/2592$.
Our construction gives a larger leading coefficient in the lower
bound. Specifically, $\PoS(G_n)=n/42+O(1)$ for even $n$ and
$\PoS(G_n)=n/58+O(1)$ for odd $n$. For sufficiently large $n$,
the treewidth and pathwidth of $G_n$ are both three for even $n$
and both four for odd $n$.

Hanaka et al.~\cite{hanaka2026} also establish a worst-case bound of
$\Theta(\sqrt n)$ for split graphs. For every block split graph $G$
they prove $\PoS(G)<2$. Together with the lower-bound construction of
Bilò et al.~\cite[Theorem~6]{bilo2018}, this gives a supremum of~$2$
over block split graphs.

\section{Model and Definitions}\label{sec:model}

For an integer $m\geq 0$, let $[m]=\{1,\ldots,m\}$, with
$[0]=\varnothing$. Let $G=(V,E)$ be a simple undirected graph on
$n\geq 1$ vertices. In the simple fractional hedonic game defined by
$G$, the players are the vertices of $G$. An outcome is a partition
$\pi=\{C_1,\ldots,C_k\}$ of $V$ into non-empty coalitions.
For each player $i$, let $\pi_i$ denote the coalition of $\pi$
containing $i$, and let $N_G(i)$ be the set of neighbours of $i$.
The utility of $i$ in a coalition $C$ containing $i$ is
$u_i(C)=|N_G(i)\cap C|/|C|$. Each player seeks to maximize
$u_i(\pi)=u_i(\pi_i)$.

For a coalition $C$, let $G[C]$ be the subgraph induced by $C$ and
$E[C]$ its edge set. The welfare of $C$ is
$W(C)=\sum_{i\in C}u_i(C)=2|E[C]|/|C|$.
The social welfare of $\pi$ is $\SW(\pi)=\sum_{C\in\pi}W(C)$.
We write $\OPT(G)=\max_\pi\SW(\pi)$ for the maximum social welfare
achievable in $G$.

Given a partition $\pi$ and a player $i$, a unilateral deviation moves
$i$ to a different coalition of $\pi$ or to a new singleton. An
\emph{improving deviation} is a unilateral deviation that strictly increases $i$'s utility. A
\emph{best response} is a choice that maximizes $i$'s utility among
these moves and the option of remaining in the current coalition.
A partition is \emph{Nash stable}, or a \emph{pure Nash equilibrium},
if it admits no improving deviation. Let $\NE(G)$ be the set of
Nash-stable partitions on $G$. The \emph{grand coalition}, consisting
of the single coalition $V$, is Nash stable, so $\NE(G)\ne\emptyset$.

If $G$ has at least one edge, the grand coalition has positive welfare.
We define the \emph{price of stability} of the game on $G$ by
\[
  \PoS(G)=\frac{\OPT(G)}{\max_{\pi\in\NE(G)}\SW(\pi)}.
\]
If $G$ is edgeless, all partitions have welfare zero and we set
$\PoS(G)=1$. For a class $\mathcal{G}$ of graphs, the price of
stability is $\sup_{G\in\mathcal{G}}\PoS(G)$. When expressing a
worst-case bound as a function of $n$, we restrict the class to graphs
on $n$ vertices.

A \emph{better-response path} is a sequence of partitions in which
each step is an improving deviation. In a \emph{best-response path},
each such move also maximizes the deviator's utility. A game has the
\emph{finite improvement property} (FIP) if every better-response path
is finite. In a finite game this is equivalent to the existence of a
\emph{generalized ordinal potential}~\cite[Lemma~2.5]{monderer1996}.
A game is \emph{weakly acyclic} if every initial partition admits a
finite better-response path to a Nash-stable
partition~\cite{fabrikant2013}. The FIP implies weak acyclicity,
which can also hold in the presence of improvement cycles.

\section{Best-response Dynamics and the Price of Stability}\label{dyn:section}

The \emph{potential method} bounds the PoS by comparing a social optimum
with a global maximizer of the game's potential, which is a Nash
equilibrium. The quality of the bound depends on the relation between
the welfare and potential functions~\cite{monderer1996,anshelevich2008}.

Bilò et al.~\cite[Theorem~13]{bilo2018} exhibit a best-response cycle
on a bipartite graph. This rules out a generalized ordinal potential
for that game. A cycle alone leaves open the possibility of guiding
the dynamics to a Nash-stable partition by choosing the deviator or
the destination coalition appropriately. We show that such a rule
cannot guarantee convergence from every initial partition. In our
construction, the next improving deviation is unique at each step
of the cycle.

\begin{theorem}\label{dyn:bip-cycle}
There exists a simple fractional hedonic game on a bipartite graph that is not weakly acyclic.
\end{theorem}

\begin{proof}
We construct a bipartite graph $G$ and an initial partition $\pi$
from which every maximal better-response path cycles.

Take two disjoint copies $A,B$ of $K_{2,3}$ and six additional
vertices $X:=\{x_0,\ldots,x_5\}$.
We identify $A$ and $B$ with their vertex sets. The left part $V_1$
of $G$ consists of $x_0,x_2,x_4$ and the four vertices in the parts
of size two of $A$ and $B$. The right part $V_2$ consists of
$x_1,x_3,x_5$ and the six vertices in the parts of size three.
In addition to the edges of $A$ and $B$, join each of $x_0,x_2,x_4$
to both $x_1$ and $x_3$, and join $x_2$ to $x_5$. Finally, join
$x_3$ to all four vertices in the parts of size two of $A$ and $B$,
and $x_4$ to all six vertices in the parts of size three.
These are all the edges of $G$ (see \Cref{fig:bipartite-graph}).

\begin{figure}[t]
  \centering
  \begin{tikzpicture}[
    x=1cm, y=.91cm,
    vertex/.style={
      circle, draw=black!80, fill=white, line width=.6pt,
      minimum size=5.7mm, inner sep=0pt, font=\small
    },
    core vertex/.style={
      circle, fill=black!85, minimum size=4.4pt, inner sep=0pt
    },
    frame/.style={
      rounded corners=4pt, draw=black!27, line width=.5pt
    },
    core edge/.style={draw=black!53, line width=.6pt},
    middle edge/.style={draw=black!85, line width=.7pt},
    to twos/.style={draw=blue!55!black, line width=.8pt, dashed},
    to threes/.style={draw=teal!65!black, line width=.8pt, dashdotted}
  ]
    \begin{scope}[on background layer]
      \fill[black!4, rounded corners=4pt]
        (-.37,-5.29) rectangle (.37,5.30);
      \fill[black!4, rounded corners=4pt]
        (5.63,-5.29) rectangle (6.37,5.30);
      \draw[frame] (-.49, 3.30) rectangle (6.49, 5.25);
      \draw[frame] (-.49,-5.25) rectangle (6.49,-3.30);
    \end{scope}
    \node at (0,5.69) {$V_1$};
    \node at (6,5.69) {$V_2$};
    \node at (3,5.52) {$A$};
    \node at (3,-5.53) {$B$};

    \node[core vertex] (a1) at (0, 4.65) {};
    \node[core vertex] (a2) at (0, 3.88) {};
    \node[core vertex] (a3) at (6, 5.00) {};
    \node[core vertex] (a4) at (6, 4.27) {};
    \node[core vertex] (a5) at (6, 3.54) {};

    \node[core vertex] (b1) at (0,-3.88) {};
    \node[core vertex] (b2) at (0,-4.65) {};
    \node[core vertex] (b3) at (6,-3.54) {};
    \node[core vertex] (b4) at (6,-4.27) {};
    \node[core vertex] (b5) at (6,-5.00) {};

    \node[vertex] (x0) at (0, 1.53) {$x_0$};
    \node[vertex] (x4) at (0,-.04) {$x_4$};
    \node[vertex] (x2) at (0,-1.44) {$x_2$};
    \node[vertex] (x1) at (6, 1.36) {$x_1$};
    \node[vertex] (x3) at (6, .04) {$x_3$};
    \node[vertex] (x5) at (6,-1.51) {$x_5$};

    \foreach \p in {a,b} {
      \foreach \i in {1,2} {
        \foreach \j in {3,4,5} {
          \draw[core edge] (\p\i) -- (\p\j);
        }
      }
    }

    \foreach \u/\v in {x0/x1,x0/x3,x2/x1,x2/x3,x4/x1,x4/x3,x2/x5} {
      \draw[middle edge] (\u) -- (\v);
    }

    \draw[to twos] (x3) .. controls (5.24, 2.85) and (2.45, 3.38) .. (a1);
    \draw[to twos] (x3) .. controls (5.02, 2.22) and (2.27, 2.98) .. (a2);
    \draw[to twos] (x3) .. controls (5.02,-2.22) and (2.27,-2.98) .. (b1);
    \draw[to twos] (x3) .. controls (5.24,-2.85) and (2.45,-3.38) .. (b2);

    \draw[to threes] (x4) .. controls (.75, 3.25) and (3.90, 3.15) .. (a3);
    \draw[to threes] (x4) .. controls (.86, 2.70) and (3.80, 2.95) .. (a4);
    \draw[to threes] (x4) .. controls (.96, 2.25) and (3.65, 2.70) .. (a5);
    \draw[to threes] (x4) .. controls (.96,-2.25) and (3.65,-2.70) .. (b3);
    \draw[to threes] (x4) .. controls (.86,-2.70) and (3.80,-2.95) .. (b4);
    \draw[to threes] (x4) .. controls (.75,-3.25) and (3.90,-3.15) .. (b5);
  \end{tikzpicture}
  \caption{The graph used in \Cref{dyn:bip-cycle}. The unlabelled vertices form the copies $A$ and $B$ of $K_{2,3}$. Dashed and dash-dotted edges join $x_3$ and $x_4$, respectively, to vertices of $A$ and $B$.}
\label{fig:bipartite-graph}
\end{figure}
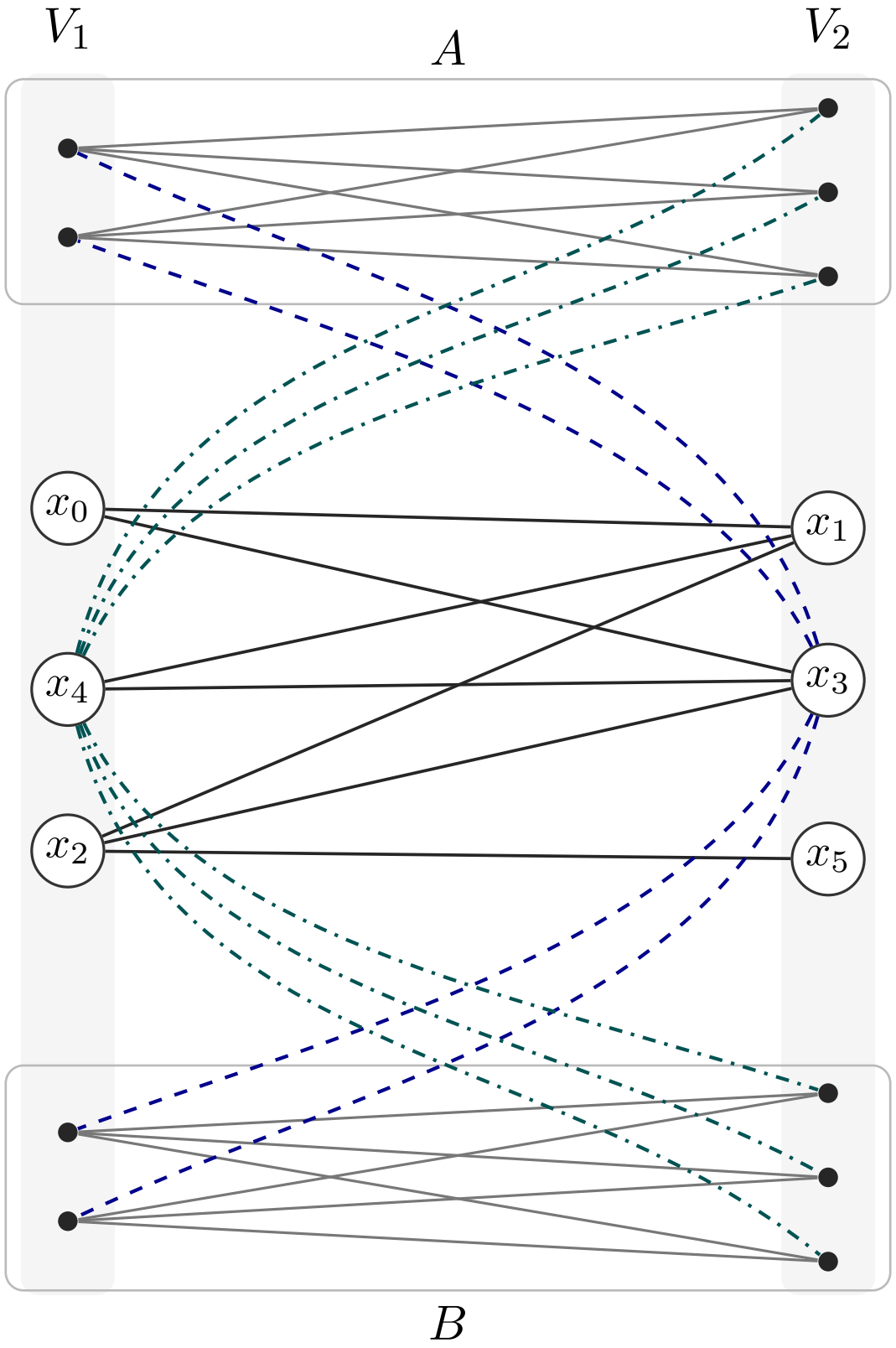

For each $S\subseteq X$, define the two-coalition partition
\[
  \pi(S)=\{A\cup S,\ B\cup(X\setminus S)\}.
\]
Start at $\pi=\pi(\varnothing)$. In every partition $\pi(S)$, each
vertex of $A\cup B$ has at least two neighbours in its own coalition,
whose size is at most eleven. It has at most one neighbour in the
other coalition, whose size is at least five. A move would therefore
give utility at most $1/6$, less than its current utility of at least
$2/11$. Forming a singleton gives utility zero, so it cannot strictly
benefit any player. Thus every improving deviation moves a vertex of
$X$ between the two coalitions and preserves the form $\pi(S)$.

\Cref{tab:bipartite-graph} reports the current utility of each $x_i$
and the utility it would obtain by switching coalitions in the first
six states. Each row has exactly one strict improvement.

\begin{figure}[tbp]
\begingroup
\small
\setlength{\arraycolsep}{3.5pt}
\setlength{\thickmuskip}{2mu}
\renewcommand{\arraystretch}{1.5}
\[
\begin{array}{@{}c|cccccc|c@{}}
 & \multicolumn{6}{c|}{\text{Utility before and after deviating}} & \\
 S & x_0 & x_1 & x_2 & x_3 & x_4 & x_5 & \text{Deviator} \\ \hline
 \varnothing & \frac{2}{11} \to 0 & \frac{3}{11} \to 0 & \frac{3}{11} \to 0 & \frac{5}{11} \to \frac{1}{3} & \boldsymbol{\frac{5}{11}} \to \boldsymbol{\frac{1}{2}} & \frac{1}{11} \to 0 & x_4 \\
 \{x_4\} & \frac{1}{5} \to 0 & \frac{1}{5} \to \frac{1}{7} & \frac{3}{10} \to 0 & \boldsymbol{\frac{2}{5}} \to \boldsymbol{\frac{3}{7}} & \frac{1}{2} \to \frac{5}{11} & \frac{1}{10} \to 0 & x_3 \\
 \{x_3,x_4\} & \boldsymbol{\frac{1}{9}} \to \boldsymbol{\frac{1}{8}} & \frac{2}{9} \to \frac{1}{8} & \frac{2}{9} \to \frac{1}{8} & \frac{3}{7} \to \frac{2}{5} & \frac{4}{7} \to \frac{2}{5} & \frac{1}{9} \to 0 & x_0 \\
 \{x_0,x_3,x_4\} & \frac{1}{8} \to \frac{1}{9} & \boldsymbol{\frac{1}{8}} \to \boldsymbol{\frac{2}{9}} & \frac{1}{4} \to \frac{1}{9} & \frac{1}{2} \to \frac{1}{3} & \frac{1}{2} \to \frac{4}{9} & \frac{1}{8} \to 0 & x_1 \\
 \{x_0,x_1,x_3,x_4\} & \frac{2}{9} \to 0 & \frac{2}{9} \to \frac{1}{8} & \boldsymbol{\frac{1}{7}} \to \boldsymbol{\frac{1}{5}} & \frac{4}{9} \to \frac{3}{8} & \frac{5}{9} \to \frac{3}{8} & \frac{1}{7} \to 0 & x_2 \\
 \{x_0,x_1,x_2,x_3,x_4\} & \frac{1}{5} \to 0 & \frac{3}{10} \to 0 & \frac{1}{5} \to \frac{1}{7} & \frac{1}{2} \to \frac{2}{7} & \frac{1}{2} \to \frac{3}{7} & \mathbf{0} \to \boldsymbol{\frac{1}{11}} & x_5 \\
\end{array}
\]
\endgroup
\caption{The first six states of the cycle. The set $S$ contains the vertices of $X$ currently with $A$. Each entry $u\to v$ gives a player's current utility $u$ and its utility $v$ after switching coalitions. Bold entries identify the unique improving deviation in each state.}
\label{tab:bipartite-graph}
\end{figure}

The six moves take the partition from $\pi(\varnothing)$ to $\pi(X)$.
By symmetry, the same six players then move in the same order back to
$B$. This returns to $\pi(\varnothing)$ and closes a cycle of length
twelve. At every state the unique improving deviation is also a best
response.
\end{proof}

The first move of this cycle illustrates the role of consent. When
$x_4$ joins $A$, both vertices in the part of size two of $A$ see
their utility fall from $3/5$ to $3/6$. Hence this move is not
individually stable. Also, the initial partition is not socially optimal.
Indeed, $X$ induces seven edges, and
\[
  \SW(\pi(\varnothing))=\frac{12}{5}+\frac{36}{11}
  <\frac{24}{5}+\frac{7}{3}=\SW(\{A,B,X\}).
\]
Thus \Cref{dyn:bip-cycle} leaves open whether every social optimum
admits an improving path to a Nash-stable partition.

\section{Linear Lower Bound for General Graphs}
\label{sec:pos-general}

Kaklamanis et al.~\cite{kaklamanis2021} conjectured that the price of stability of simple fractional hedonic games is bounded by a constant. The following theorem disproves this conjecture. Hanaka et
al.~\cite{hanaka2026} obtained the same asymptotic lower bound using a different construction.

\begin{theorem}\label{thm:general-pos}
The worst-case price of stability of simple fractional hedonic games
on $n$-vertex graphs is $\Omega(n)$. More precisely, for each $n\geq 2$
there is a graph $G_n$ whose unique Nash-stable partition is the grand
coalition and for which
\[
  \PoS(G_n)=\frac{n}{42+16\delta}+O(1),
  \qquad \delta=n\bmod 2.
\]
\end{theorem}
\begin{proof}
Fix $n\geq 2$ and let $\delta=n\bmod 2$. Write
$n=12k+2+\delta+2r$, where $k\geq 0$ and $0\leq r\leq 5$ are
integers. In $G_n$, the set $P$ of \emph{special vertices} consists
of $q$ and $h$ if $n$ is even, and of $q$, $h$, and $h'$ if $n$ is odd.
Make $P$ a clique. Add the following disjoint sets of vertices.
\begin{itemize}
    \item A set $Y$ of $6k+r$ vertices, each adjacent to every vertex of $P$.
    \item A set $Z$ of $4k+r$ vertices, each adjacent only to $q$.
    \item $k$ pairs of adjacent twins $\{x_i,\overline{x}_i\}$, $i\in[k]$.
    Both vertices of each pair are adjacent to every vertex of $P$.
\end{itemize}
There are no other edges. Thus $G_n$ is connected and has
$(2+\delta)+(6k+r)+(4k+r)+2k=n$ vertices (see \Cref{fig:graph-family-gn}).

\begin{figure}[t]
  \centering
  \begin{tikzpicture}[
    x=.91cm, y=.84cm,
    vertex/.style={
      circle, draw=black!80, fill=white, line width=.65pt,
      minimum size=6.7mm, inner sep=0pt, font=\small
    },
    special/.style={vertex, fill=black!7},
    odd vertex/.style={
      vertex, densely dashed, draw=blue!57!black, text=blue!57!black,
      fill=blue!3
    },
    edge/.style={draw=black!75, line width=.65pt},
    odd edge/.style={edge, draw=blue!57!black, densely dashed},
    group label/.style={align=center, font=\footnotesize, inner sep=1pt}
  ]
    \node[special]    (q)  at (-2.00, .12) {$q$};
    \node[special]    (h)  at ( 0.00,1.53) {$h$};
    \node[odd vertex] (hp) at ( 2.00, .12) {$h'$};
    \node[vertex]     (y)  at ( 0.00,2.86) {$y$};
    \node[vertex]     (z)  at (-3.75, .12) {$z$};
    \node[vertex]     (xi) at (-.97,-1.84) {$x_i$};
    \node[vertex]     (xb) at ( .97,-1.84) {$\overline{x}_i$};

    \foreach \u/\v in {q/h,q/y,h/y,q/z,q/xi,q/xb,h/xi,h/xb,xi/xb} {
      \draw[edge] (\u) -- (\v);
    }

    \foreach \v in {q,h,y,xi,xb} {
      \draw[odd edge] (hp) -- (\v);
    }

    \node[group label] at ( 0.00,3.82) {$Y$\\[1pt]$6k+r$ vertices};
    \node[group label] at (-3.75,-.85) {$Z$\\[1pt]$4k+r$ vertices};
    \node[group label] at ( 0.00,-2.56) {$k$ twin pairs};
  \end{tikzpicture}
  \caption{The family \(G_n\). Repeat the displayed incidences for
    every vertex of \(Y\) and \(Z\) and for each twin pair. The dashed
    vertex \(h'\) and its incident edges are present only for odd \(n\).}
  \label{fig:graph-family-gn}
\end{figure}
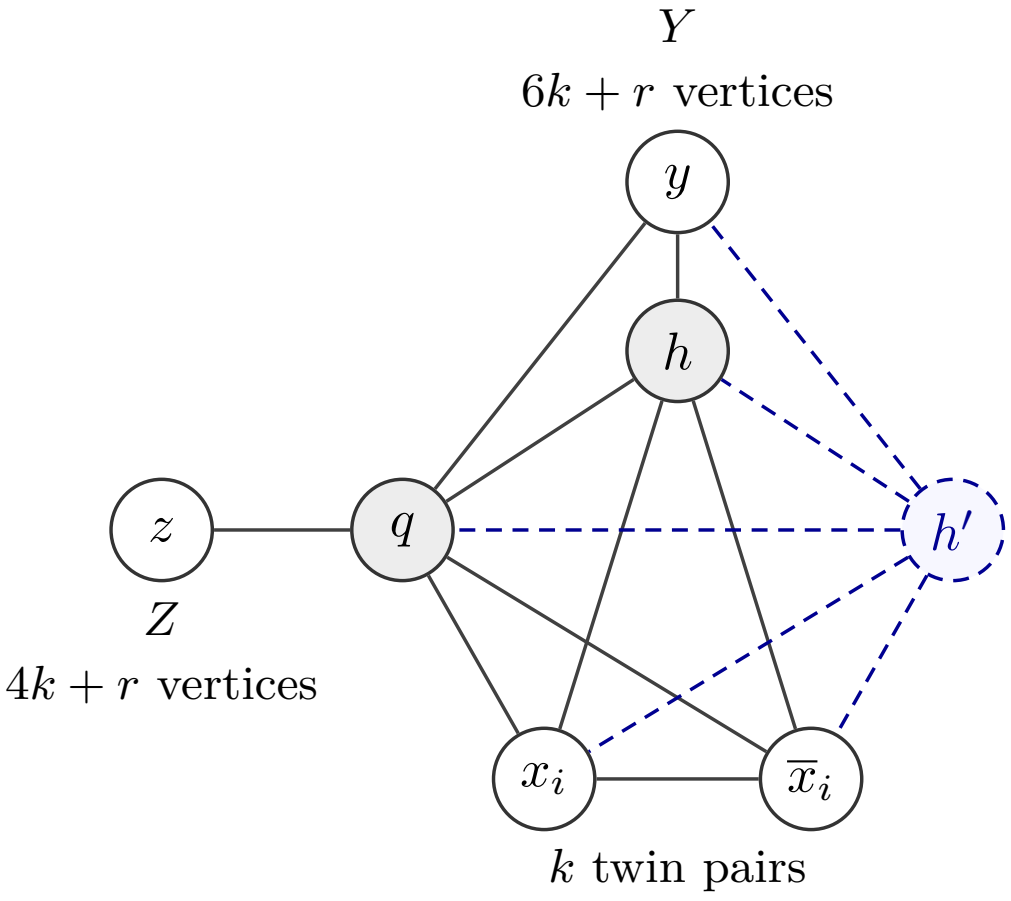

Fix a Nash-stable partition $\pi$ of $G_n$. Since $G_n$ has no isolated
vertices, any player with utility zero could strictly improve by joining
a coalition containing a neighbour. Hence every player has positive
utility in $\pi$. Every vertex in $Z$ must therefore be in the same
coalition as $q$, and every vertex in $Y$ must share a coalition with
at least one special vertex.

Two distinct vertices are \emph{twins} if they have the same
neighbours outside the pair. We first show that adjacent twins must
share a coalition~\cite[Lemma~1]{kaklamanis2021}. Suppose that
adjacent twins $u$ and $v$ lie in different coalitions, with
the utility of $u$ at most that of $v$. Let $m$ be the size of $v$'s
coalition and let $d\le m-1$ be the number of $v$'s neighbours in
it. If $u$ joins that coalition, it has $d+1$ neighbours there, namely
$v$ and the $d$ neighbours of $v$ in that coalition. Its utility would
exceed the current utility of $v$ by
\[
  \frac{d+1}{m+1}-\frac dm=\frac{m-d}{m(m+1)}>0.
\]
Thus $u$ would strictly improve, a contradiction. Each pair
$\{x_i,\overline{x}_i\}$ therefore lies in the same coalition.
For odd $n$, the same argument applies to $h$ and $h'$.

Suppose that $q$ and $h$ belong to different coalitions of sizes $Q$
and $H$, respectively. Since $q$ is adjacent to every other vertex, it
would improve by joining any coalition of size at least $Q$. Thus
$Q>H$. All vertices outside these two coalitions belong to intact
twin pairs, so $Q+H$ has the same parity as $n$.

If $n$ is even, then $Q\geq H+2$. A vertex of $Y$ with $q$ would
obtain $1/(H+1)>1/Q$ by joining $h$. If $n$ is odd, then
$Q\geq H+1$ and the same move would give $2/(H+1)>1/Q$, since
$h$ and $h'$ are together. In either case all vertices of $Y$ must
be with $h$. Consequently,
\[
  Q\leq 1+(4k+r)+2k=6k+r+1\leq 6k+r+1+\delta\leq H,
\]
contradicting $Q>H$.

It follows that all special vertices and all of $Y\cup Z$ belong to
coalition $S$. Suppose that there is another coalition $C\ne S$.
It consists of $p\geq 1$ twin pairs, so $h$ would obtain utility
$2p/(2p+1)\geq 2/3$ by joining $C$. Let $j$ be the number of twin
pairs in $S$. Then $j\leq k-1$ and the utility of $h$ in $S$ is
\[
\frac{6k+r+1+\delta+2j}{10k+2r+2+\delta+2j}.
\]
It increases with $j$, because subtracting the numerator from the
denominator gives the positive constant $4k+r+1$. At $j=k-1$ the
ratio is
\[
\frac{8k+r+\delta-1}{12k+2r+\delta}<\frac23,
\]
where the strict inequality follows from
$2(12k+2r+\delta)-3(8k+r+\delta-1)=r+3-\delta>0$.
Thus, $h$ could improve by leaving $S$, contrary to Nash stability.

We conclude that the grand coalition is the unique Nash-stable
partition of $G_n$. For even $n$, the special edge, the edges incident
to $Y$ and $Z$, and the edges incident to the twin pairs contribute
$1+2(6k+r)+(4k+r)+5k=21k+3r+1$ edges in total. For odd $n$, the
extra vertex $h'$ contributes $2+(6k+r)+2k$ more edges. Hence
\[
  W(V)=\frac{2(21k+3r+1+\delta(8k+r+2))}{12k+2r+2+\delta}.
\]

The partition with one coalition per twin pair and a single coalition
containing all remaining vertices has welfare at least $k$, since
each pair contributes one. To bound the optimal welfare from above,
let $p_C=|C\cap P|$ and let $m_C$ be the number of twin pairs
$\{x_i,\overline{x}_i\}$ contained in $C$. Every edge of $G[C]$
either meets $P$ or is one of these $m_C$ edges. Each special vertex
has at most $|C|-1$ neighbours in $C$. Hence
$|E[C]|\leq p_C(|C|-1)+m_C$, and
\[
   W(C)\leq\frac{2p_C(|C|-1)+2m_C}{|C|}\leq 2p_C+m_C,
\]
where the last inequality holds because $m_C>0$ implies $|C|\geq 2$.
In any partition, $\sum_C p_C=2+\delta$ and $\sum_C m_C\leq k$.
Combining the two bounds gives
$k\leq\OPT(G_n)\leq k+2(2+\delta)$.
Since $k=n/12+O(1)$ and the unique Nash-stable partition has welfare
$(21+8\delta)/6+O(1/n)$, it follows that
\[
  \PoS(G_n)=\frac{n}{42+16\delta}+O(1).
\]
Moreover, for $k\ge 1$, both the treewidth and the pathwidth of $G_n$
are $3+\delta$. Indeed, $P$ together with any twin pair induces a
clique of size $4+\delta$. A matching path decomposition consists of
one bag $P\cup\{x_i,\overline{x}_i\}$ per twin pair and one bag
$P\cup\{v\}$ per vertex $v\in Y\cup Z$, in any order. Every edge
lies in one of these bags. Each special vertex occurs in every bag,
and each other vertex occurs in exactly one bag.
\end{proof}

\section{Upper Bound for Triangle-Free Graphs}\label{sec:restricted-upper}

In this section, we prove the following result.

\begin{theorem}\label{thm:restricted-upper}
The price of stability of simple fractional hedonic games played on triangle-free graphs is at most $120/119$.
\end{theorem}

\subsection{Characterizing an Optimal Partition}

We first show that some social optimum consists entirely of bicliques and singletons.

\begin{lemma}\label{lem:biclique-refinement}
Every triangle-free graph has a welfare-optimal partition
whose coalitions induce either complete bipartite graphs or singletons.
\end{lemma}
\begin{proof}
First, consider a coalition $H$ such that $G[H]$ is non-bipartite.
For this part of the proof, write $n=|H|$ and $m=|E[H]|$.
Since $G[H]$ is triangle-free and contains an odd cycle, $n\geq 5$.
For any edge $\{u,v\}\in E[H]$, splitting off $\{u,v\}$ as a separate
coalition changes social welfare by
\[
1+\frac{2(m-d_u-d_v+1)}{n-2}-\frac{2m}{n}=\frac{n^2-2n(d_u+d_v)+4m}{n(n-2)},
\]
where $d_u$ and $d_v$ denote the degrees of $u$ and $v$ within $H$.
Suppose this change is negative for every edge, and let $\alpha=2m/n^2$.
Then
\begin{equation}\label{eq1}
d_u+d_v>n(1/2+\alpha)
\end{equation}
for every edge $\{u,v\}\in E[H]$. Since $G$ is triangle-free, the neighbourhoods of
adjacent vertices are disjoint. Thus $d_u+d_v\leq n$ and \eqref{eq1} implies
$\alpha<1/2$.

For a non-isolated vertex $u$ of $G[H]$, let $N_H(u)$ denote its neighbourhood in $G[H]$.
By triangle-freeness, $N_H(u)$ is independent, so each edge contributes at most once to the
sum of the degrees of $u$'s neighbours. Summing \eqref{eq1} over these neighbours gives
\[
n d_u(1/2+\alpha)
< \sum_{v\in N_H(u)}(d_u+d_v)
= d_u^2+\sum_{v\in N_H(u)}d_v
\le d_u^2+m,
\]
which implies $d_u(n(1/2+\alpha)-d_u)<m$.
Setting $x:=d_u/n$, this is $(x-\alpha)(x-1/2)>0$. Thus, every
non-isolated vertex has degree below $\alpha n$ or above $n/2$.
Let $L$ and $U$ be the sets of non-isolated vertices in these two degree ranges, respectively.
If two vertices $u,v\in L$ were adjacent, then $d_u+d_v<2\alpha n<n(1/2+\alpha)$,
contradicting \eqref{eq1}. Similarly, two adjacent vertices in $U$ would have degree sum
greater than $n$, contradicting triangle-freeness. Thus $L$ and $U$ are independent.
Assigning the isolated vertices to either side gives a bipartition of $G[H]$, a contradiction.
Thus some edge $\{u,v\}$ of $G[H]$ has the property that replacing $H$ by the two coalitions $\{u,v\}$ and $H\setminus\{u,v\}$ does not decrease social welfare. Call this replacement \emph{operation one}.

Next, let $H$ be a coalition for which $G[H]$ is bipartite with
parts $A,B$ of sizes $a,b>0$ and $0<m=|E[H]|<ab$.
We first choose non-negative integers $a_1,a_2,b_1,b_2$ with $a_1+a_2=a$, $b_1+b_2=b$,
$s_i:=a_i+b_i>0$ for $i=1,2$, and
$\Delta:=|a_1b_2-a_2b_1|\le 1$.
If $d=\gcd(a,b)>1$, take $(a_1,b_1)=(a/d,b/d)$, so $\Delta=0$.
If $a,b>1$ are coprime, choose $1\le a_1<a$ such that
$a_1b\equiv 1\pmod a$ and put $b_1=(a_1b-1)/a$.
Then $b_1$ is an integer with $0<b_1<b$, and
\[
  \Delta=|a_1(b-b_1)-(a-a_1)b_1|=|a_1b-ab_1|=1.
\]
If $\min\{a,b\}=1$, assume without loss of generality that $a=1$
and choose $(a_1,b_1)=(0,1)$, again giving $\Delta=1$.

Choose $A_1\subseteq A$ and $B_1\subseteq B$ independently and
uniformly among the subsets of sizes $a_1$ and $b_1$, respectively.
Set $A_2=A\setminus A_1$, $B_2=B\setminus B_1$, $H_i=A_i\cup B_i$,
and $m_i=|E[H_i]|$. For $i=1,2$, each edge $e\in E[H]$ satisfies
\[
  \Pr(e\in E[H_i])=\frac{a_i}{a}\frac{b_i}{b}.
\]
It follows by linearity of expectation that
$\mathbb{E}[m_i]=ma_ib_i/(ab)$. Define the integer-valued random variable
$Y=(a+b)(s_1m_2+s_2m_1)-ms_1s_2$. Then
\[
  W(H_1)+W(H_2)-W(H)=\frac{2Y}{(a+b)s_1s_2}.
\]
Using $a=a_1+a_2$, $b=b_1+b_2$ and $s_i=a_i+b_i$, we obtain
\begin{align*}
  \mathbb{E}[Y]
  &=\frac{m}{ab}\big((a+b)(s_1a_2b_2+s_2a_1b_1)-ab s_1s_2\big)\\
  &=-\frac{m}{ab}(a_1b_2-a_2b_1)^2
    \ge -\frac{m}{ab}>-1.
\end{align*}
If every realization had $Y<0$, integrality would imply $Y\le -1$
in every realization, contradicting the last inequality. Thus some
split preserves or increases welfare. Call such a split \emph{operation two}.

Start from an arbitrary socially optimal partition $\pi^*$. Split any edgeless coalition
of size at least two into singletons. Apply operation one to any coalition inducing a non-bipartite graph and operation two to any coalition inducing an incomplete bipartite graph with at least one edge. Repeat while any rule applies. Every step increases the number of
coalitions and weakly increases welfare. Since $\pi^*$ is optimal, every step preserves welfare. The process terminates after at most $|V|-1$ steps, at which point each coalition is a singleton or
induces a complete bipartite graph.
\end{proof}

\subsection{Characterizing a Nash-Stable Partition of High Social Welfare}

Bil\`o et al.~\cite[Lemma~3]{bilo2015} showed that, on a triangle-free graph, every
welfare-maximizing partition into stars and singletons is Nash stable. We extend their approach by enlarging
the family of allowed induced subgraphs.

Write \(S_h=K_{1,h}\) for \(h\ge1\), so that \(S_1\) is a pair. Let \(\mathcal F\) consist
of singletons, stars, and the bicliques \(K_{2,3}, K_{4,5}, K_{2,5}\).
A partition is \emph{over $\mathcal F$} if every coalition induces a graph in $\mathcal F$.

\begin{lemma}\label{lem:family-stable}
In a triangle-free graph, every partition that maximizes social welfare among partitions over $\mathcal F$ is Nash stable.
\end{lemma}
\begin{proof}
Let $\pi$ maximize social welfare among partitions over $\mathcal F$ and suppose that
a player $i$ has an improving deviation. Joining a new singleton would give $i$ utility zero,
so $i$ must have at least one neighbour in the destination coalition.
We will contradict the optimality of $\pi$ by repartitioning the source and destination
coalitions within $\mathcal F$ to increase welfare.

For each non-star biclique in $\mathcal F$, the following table gives the welfare loss
when one vertex is deleted and the remaining vertices are retiled as indicated.
\begin{center}
\begin{tabular}{@{}lcc@{}}
\toprule
Source & Delete from larger side & Delete from smaller side\\
\midrule
\(K_{2,3}\) & \(2/5\) \quad (two pairs)
             & \(9/10\) \quad (\(S_3\))\\
\(K_{4,5}\) & \(4/9\) \quad (four pairs)
             & \(32/45\) \quad (\(K_{2,3},S_2\))\\
\(K_{2,5}\) & \(4/21\) \quad (two \(S_2\))
             & \(25/21\) \quad (\(S_5\))\\
\bottomrule
\end{tabular}
\end{center}
Deleting a leaf from $S_h$, $h\ge2$, costs $2/[h(h+1)]$. Deleting
a singleton costs zero.

Triangle-freeness implies that the neighbours
of $i$ in a complete bipartite destination lie on a single side. We distinguish the following cases.

\textit{The neighbours of $i$ lie on the larger side of a non-star destination.}
Joining either $K_{2,3}$ or $K_{4,5}$ gives $i$ utility at most $1/2$.
Hence $i$ must be a singleton, a leaf of $S_h$ with $h\ge2$, or a vertex
on the larger side of a non-star biclique.
Pair $i$ with one of its neighbours in the destination to form a new
coalition $C$ and retile the rest of the destination using the larger-side
deletion column. The gain at the destination is at least $1-4/9=5/9$,
whereas the loss at the source is at most $4/9$.

Joining $K_{2,5}$ gives $i$ utility at most $5/8$. Thus $i$ can be a
singleton, an endpoint of $S_1$, a leaf of $S_h$ with $h\ge2$, a vertex
on either side of $K_{2,3}$ or $K_{4,5}$, or a vertex on the larger side
of $K_{2,5}$. Pair $i$ with a neighbour in the destination to form $C$
and retile the remaining vertices of the destination as two copies of $S_2$.
The gain at the destination is $1-4/21=17/21$. The loss at the source
is strictly smaller except when $i$ is an endpoint of $S_1$ or lies on
the smaller side of $K_{2,3}$. In these two cases, add to $C$ a neighbour
of $i$ from the source. By triangle-freeness, $C$ now induces $S_2$.
If the source was $S_1$, it is now empty, giving a net gain of
$4/3-4/21-1>0$. If it was $K_{2,3}$, it now induces $S_2$, giving a net
gain of $4/3-4/21+4/3-12/5>0$.

\textit{The neighbours of $i$ lie on the smaller side of a non-star destination.}
Joining $K_{2,3}$ gives $i$ utility at most $1/3$. Thus $i$ must be a
singleton, a leaf of $S_h$ with $h\ge3$, or a vertex on the larger side of
$K_{2,5}$. The loss at the source is at most $4/21$. Use the two smaller-side
vertices as centres of two $S_2$ stars. Assign $i$ to a centre adjacent to it
and distribute the three original larger-side vertices to fill the remaining
leaf positions. The gain at the destination is $4/3+4/3-12/5=4/15$,
so the net gain is at least $4/15-4/21=8/105>0$.

Joining $K_{2,5}$ gives $i$ utility at most $1/4$. Thus $i$ must be a
singleton or a leaf of $S_h$ with $h\ge4$. The loss at the source is at
most $1/10$. Use the two smaller-side vertices as centres of two $S_3$ stars.
Assign $i$ to a centre adjacent to it and fill the remaining leaf positions
with the five original larger-side vertices. The gain at the destination is
$3/2+3/2-20/7=1/7>1/10$.

Joining $K_{4,5}$ gives $i$ utility at most $2/5$. Thus $i$ must be a
singleton, a leaf of $S_h$ with $h\ge2$, or a vertex on the larger side of
$K_{2,5}$. The loss at the source is at most $4/21$, except when $i$ is a
leaf of $S_2$, in which case it is $1/3$. If $i$ has at least two neighbours
in the destination, use two of them, $i$, and two original larger-side
vertices to form a $K_{2,3}$. The remaining vertices form a second $K_{2,3}$.
The gain at the destination is $12/5+12/5-40/9=16/45>1/3$.
If $i$ has only one neighbour in the destination, the offer is $1/10$,
which excludes $S_2$ as a source. Pair $i$ with its neighbour and tile the
remaining $K_{3,5}$ as $S_2$ and $K_{2,3}$. The gain at the destination is
$1+4/3+12/5-40/9=13/45>4/21$.

\textit{The destination is a singleton or a star.}
For a singleton destination adjacent to $i$, joining gives utility
$1/2$ and adds one unit of welfare before accounting for the source.
Here $i$ must be a singleton, a leaf of a star $S_h$ with $h\ge2$,
or a vertex on the larger side of a non-star biclique.
In each case the deletion cost is at most $4/9$.

Joining a pair offers at most $1/3$. Thus $i$ must be a singleton,
a leaf of $S_h$ with $h\ge3$, or a vertex on the larger side of $K_{2,5}$. The enlarged pair is an induced
$S_2$, whose welfare gain $1/3$ exceeds each source deletion cost.

Now suppose the destination is $S_j$ with $j\ge2$. If $i$ sees
its centre, the offer is $1/(j+2)$. A strict improvement is possible
from a singleton or from a leaf of $S_h$ with $h\ge j+2$. Enlarging
$S_j$ gives a gain of $2/[(j+1)(j+2)]$, which exceeds the source
deletion cost.

If $i$ sees a leaf of $S_j$, pair $i$ with one such leaf. The gain
from the destination, $1-2/[j(j+1)]\ge2/3$, exceeds the deletion
cost of a singleton, a leaf of $S_h$ with $h\ge2$, or a larger-side
vertex of a non-star biclique. If $i$ is the centre of $S_h$,
including an endpoint of a pair when $h=1$, a strict improvement
requires $j/(j+2)>h/(h+1)$ and hence $j>2h$. Move an adjacent
destination leaf to the source star instead. Both coalitions are
still induced stars by triangle-freeness. The gain
$2/[(h+1)(h+2)]$ exceeds the loss $2/[j(j+1)]$.

Finally, if $i$ is on the smaller side of $K_{2,3}$, $K_{4,5}$,
or $K_{2,5}$, it earns more than $1/2$ and must see more than
half of the $j$ leaves to improve. The three sources require
$j\ge4$, $j\ge3$, and $j\ge6$, respectively, even if $i$ sees
all leaves. Build two stars centred at $i$ and at the old centre
of $S_j$, with $i$ receiving $\lfloor j/2\rfloor$ of its
neighbours and the old centre keeping the remaining leaves. The
gain at the destination is
\[
\frac{2\lfloor j/2\rfloor}{\lfloor j/2\rfloor+1}
+\frac{2\lceil j/2\rceil}{\lceil j/2\rceil+1}
-\frac{2j}{j+1}.
\]
It increases with $j$, because adding a leaf to either smaller
star increases welfare by more than adding a leaf to $S_j$.
The respective minimum gains are $16/15$, $5/6$, and $9/7$,
each exceeding the deletion cost of its source.

Each case yields a welfare-increasing repartition within
$\mathcal F$, a contradiction.
\end{proof}

\subsection{Tiling an Optimal Partition}

We now show how to tile a partition whose coalitions induce either complete bipartite graphs or singletons by using only elements of $\mathcal{F}$.

\begin{lemma}\label{lem:integer-tiling}
Every coalition inducing a complete bipartite graph admits a partition over $\mathcal F$
that preserves at least $119/120$ of its welfare.
\end{lemma}
\begin{proof}
Fix a coalition inducing $K_{a,b}$ with $1\leq a\leq b$ and set $r:=b/a\geq 1$.
Its total welfare is $2ab/(a+b)$. Dividing by $a$ gives the welfare per smaller-side vertex,
\[
\frac{1}{a}\cdot\frac{2ab}{a+b}=\frac{2b}{a+b}=\frac{2r}{1+r}.
\]
Define $\delta:=a\bmod 2$, $\rho:=b\bmod a$, and $h:=\lfloor r\rfloor$.
The table specifies the coalition types and their multiplicities for each range of $r$.
The last column gives the total welfare of the tiling divided by $a$.
\begin{center}
\setlength{\tabcolsep}{4pt}
\renewcommand{\arraystretch}{1.2}
\begin{tabular}{@{}llll@{}}
\toprule
Range of \(r\) & Coalition types & Number per type & Welfare divided by $a$\\
\midrule
$[1,5/4]$   & $(K_{4,5},S_1)$             & $(b-a,5a-4b)$ & $(5+4r)/9$\\
$[5/4,3/2]$ & $(K_{4,5},K_{2,3},S_1)$     & $\bigl(\frac{3a-2b-\delta}{2},\frac{4b-5a+\delta}{2},\delta\bigr)$ & \((30+16r-\delta/a)/45\)\\
$[3/2,2]$   & $(K_{2,3},S_2)$             & $(2a-b,2b-3a)$ & \((12+4r)/15\)\\
$[2,5/2]$   & $(K_{2,5},S_2)$             & $(b-2a,5a-2b)$ & \((20+4r)/21\)\\
$[5/2,3]$   & $(K_{2,5},S_3)$             & $(3a-b,2b-5a)$ & \((15+2r)/14\)\\
$[h,h+1)$, $h\geq 3$ & $(S_h,S_{h+1})$   & $(a-\rho,\rho)$ &
$\frac{2(r+h(h+1))}{(h+1)(h+2)}$\\
\bottomrule
\end{tabular}
\end{center}
For the first row, $r\geq 1$ and $r\leq 5/4$ imply $b-a\geq 0$ and $5a-4b\geq 0$, respectively. The decomposition comes from $a-4(b-a)=b-5(b-a)=5a-4b$. For the second row, $r\geq 5/4$ implies $4b-5a+\delta\geq 0$. Also, $r\leq3/2$
gives $3a-2b\ge0$, and $3a-2b$ has parity $\delta$. Hence
$3a-2b-\delta\ge0$. Both counts with denominator $2$ are integers. Writing $x=(3a-2b-\delta)/2$ and $y=(4b-5a+\delta)/2$, we have $a-4x-2y=b-5x-3y=\delta$. For the third row, $r\geq 3/2$ and $r\leq 2$ imply $2b-3a\geq 0$ and $2a-b\geq 0$, respectively. The decomposition comes from $a-2(2a-b)=2b-3a$ and $b-3(2a-b)=2(2b-3a)$. For the fourth row, $r\geq 2$ and $r\leq 5/2$ imply $b-2a\geq 0$ and $5a-2b\geq 0$, respectively. The decomposition comes from $a-2(b-2a)=5a-2b$ and $b-5(b-2a)=2(5a-2b)$. For the fifth row, $r\geq 5/2$ and $r\leq 3$ imply $2b-5a\geq 0$ and $3a-b\geq 0$, respectively. The decomposition comes from $a-2(3a-b)=2b-5a$ and $b-5(3a-b)=3(2b-5a)$. For the last row, $b=ah+\rho$ with $0\leq \rho<a$. The decomposition is obtained by first taking $a$ stars with $h$ leaves and then adding one additional leaf to $\rho$ of them.

Let $f(r):=2r/(1+r)$. To bound the ratio of the original welfare to the tiled
welfare, observe that for $A,B>0$,
\[
\frac{f(r)}{A+Br}=\frac{2}{A+B+A/r+Br}
\leq \frac{2}{A+B+2\sqrt{AB}},
\]
with equality at $r=\sqrt{A/B}$.
The resulting upper bounds in rows $1,3,4,5$ are
\[
\frac{18}{9+4\sqrt5},\quad
\frac{15/2}{4+2\sqrt3},\quad
\frac{42}{24+8\sqrt5},\quad
\frac{28}{17+2\sqrt{30}},
\]
all below $175/174$. The corresponding upper bound in the last row is
$(h+1)(h+2)/(1+\sqrt{h(h+1)})^2$. Its excess above one equals
$(\sqrt{h+1}-\sqrt h)^2/(1+\sqrt{h(h+1)})^2$, so the largest
value for $h\ge3$ is $20/(13+4\sqrt3)<175/174$.
For the second row, if $a$ is even or $a\ge 7$, then $\delta/a\le 1/7$. Hence the ratio of the original welfare to the tiled welfare is at most $\frac{90r}{(1+r)(30-1/7+16r)}\leq \frac{90}{46-1/7+8\sqrt{30-1/7}}<\frac{175}{174}$.
For odd $a<7$, the constraint $r\in [5/4,3/2]$ leaves only $(a,b)=(3,4)$ and $(5,7)$. The tiling of $K_{5,7}$ into two copies of $K_{2,3}$ and one $S_1$
has welfare $29/5$, giving a ratio $175/174$. The tiling of
$K_{3,4}$ into one $K_{2,3}$ and one $S_1$ has welfare $17/5$
and ratio $120/119$. Thus every tiling in the table retains at least $119/120$ of the original welfare.
\end{proof}

\begin{proof}[Proof of \Cref{thm:restricted-upper}]
Take an optimal partition as in \Cref{lem:biclique-refinement},
and tile its bicliques using \Cref{lem:integer-tiling}.
A welfare-maximizing partition over \(\mathcal F\) does at least
as well and is Nash stable by \Cref{lem:family-stable}.
\end{proof}

\section{Lower Bound for Bipartite Graphs}

We prove a lower bound of $3832/3801\approx 1.008156$ on the worst-case price of stability for bipartite graphs. Since every bipartite graph is triangle-free, this lower bound and the upper bound of $120/119\approx 1.008403$ from Theorem~\ref{thm:restricted-upper} place the worst-case price of stability for each class in an interval of width less than $2.5\cdot 10^{-4}$.

\begin{theorem}\label{thm:lb-bipartite}
The supremum of the price of stability over simple fractional hedonic games on bipartite graphs is at least $3832/3801$.
\end{theorem}

Let $r$ be a positive multiple of $155$ and set $s:=12r/155$. We construct a bipartite graph $G=(V_1\cup V_2,E)$ as follows.
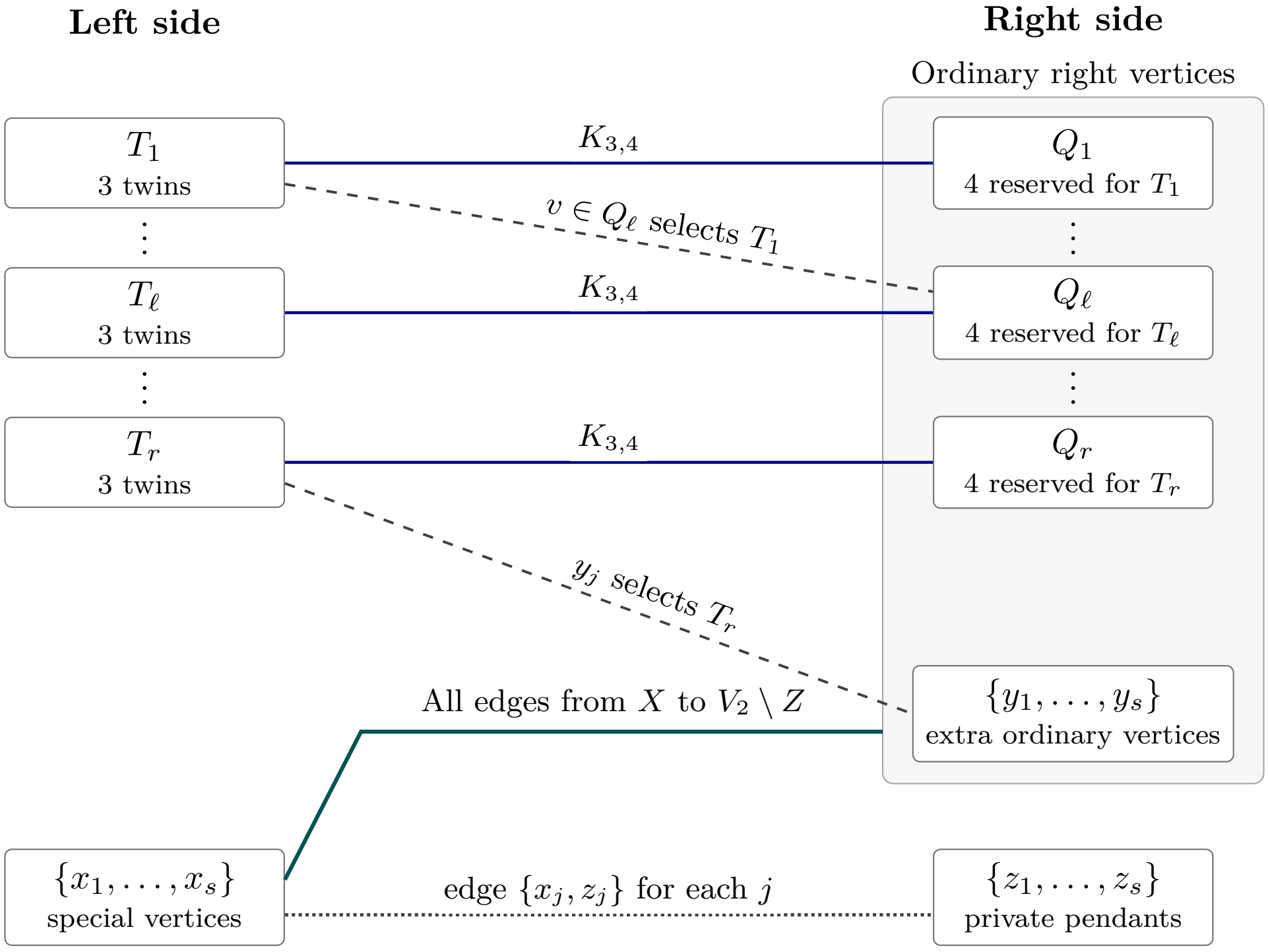
\begin{figure}[tbp]
\centering
\begin{tikzpicture}[
  font=\small,
  group/.style={
    draw=black!55, rounded corners=2pt, fill=white,
    minimum width=2.8cm, minimum height=9mm, align=center
  },
  reserved/.style={draw=blue!55!black, line width=.85pt},
  sampled/.style={draw=black!75, dashed, line width=.75pt},
  universal/.style={draw=teal!65!black, line width=1.15pt},
  private/.style={draw=black!75, densely dotted, line width=.95pt},
  edge note/.style={font=\footnotesize, fill=white, inner sep=2pt}
]
  \filldraw[fill=black!3, draw=black!35, rounded corners=3pt]
    (7.40,-6.22) rectangle (11.22,.66);

  \node[font=\small\bfseries] at (0,1.42) {Left side};
  \node[font=\small\bfseries] at (9.31,1.42) {Right side};
  \node[font=\footnotesize] at (9.31,.88) {Ordinary right vertices};

  \node[group] (Ti) at (0,0)    {\(T_1\)\\[-1pt]\scriptsize 3 twins};
  \node at (0,-0.65) {$\vdots$};
  \node[group] (Tl) at (0,-1.5) {\(T_\ell\)\\[-1pt]\scriptsize 3 twins};
  \node at (0,-2.15) {$\vdots$};
  \node[group] (Tr) at (0,-3.0) {\(T_r\)\\[-1pt]\scriptsize 3 twins};
  \node[group] (X)  at (0,-7.36)
    {\(\{x_1,\ldots,x_s\}\)\\[-1pt]\scriptsize special vertices};

  \node[group] (Ri) at (9.31,0)
    {\(Q_1\)\\[-1pt]\scriptsize 4 reserved for \(T_1\)};
  \node at (9.31,-0.65) {$\vdots$};
  \node[group] (Rl) at (9.31,-1.5)
    {\(Q_\ell\)\\[-1pt]\scriptsize 4 reserved for \(T_\ell\)};
  \node at (9.31,-2.15) {$\vdots$};
  \node[group] (Rr) at (9.31,-3.0)
    {\(Q_r\)\\[-1pt]\scriptsize 4 reserved for \(T_r\)};
  \node[group] (Y) at (9.31,-5.52)
    {\(\{y_1,\ldots,y_s\}\)\\[-1pt]\scriptsize extra ordinary vertices};
  \node[group] (Z) at (9.31,-7.36)
    {\(\{z_1,\ldots,z_s\}\)\\[-1pt]\scriptsize private pendants};

  \draw[reserved] (Ti.east) -- node[edge note, above] {\(K_{3,4}\)} (Ri.west);
  \draw[reserved] (Tl.east) -- node[edge note, above] {\(K_{3,4}\)} (Rl.west);
  \draw[reserved] (Tr.east) -- node[edge note, above] {\(K_{3,4}\)} (Rr.west);

  \draw[sampled] ([yshift=-6pt]Ti.east)
    -- node[edge note, pos=.58, above, sloped] {\(v\in Q_\ell\) selects \(T_1\)}
    ([yshift=6pt]Rl.west);
  \draw[sampled] ([yshift=-6pt]Tr.east)
    -- node[edge note, pos=.58, above, sloped] {\(y_j\) selects \(T_r\)}
    (Y.west);

  \draw[universal] ([yshift=5pt]X.east) -- (2.17,-5.70)
    |- (7.40,-5.70);
  \node[edge note, above] at (4.70,-5.65)
    {All edges from \(X\) to \(V_2\setminus Z\)};

  \draw[private] ([yshift=-5pt]X.east)
    -- node[edge note, above] {edge $\{x_j,z_j\}$ for each \(j\)}
    ([yshift=-5pt]Z.west);
\end{tikzpicture}
\caption{The bipartite graph $G=(V_1\cup V_2,E)$ used in the proof of Theorem~\ref{thm:lb-bipartite}. The left side $V_1=T_1\cup\ldots\cup T_r\cup X$ contains $r$ twin triples $T_1,\ldots,T_r$ and $s$ special vertices $X=\{x_1,\ldots,x_s\}$, where $s=12r/155$. The right side $V_2=Q_1\cup\ldots\cup Q_r\cup Y\cup Z$ contains $r$ reserved quadruples $Q_1,\ldots,Q_r$, the $s$ extra vertices $Y=\{y_1,\ldots,y_s\}$, and the $s$ private pendants $Z=\{z_1,\ldots,z_s\}$. Each dashed link shows a sampled incidence of a single right vertex with all three vertices of a triple. Three representative triples and two sampled incidences are shown.}
\label{fig:bipartite-lower-bound}
\end{figure}
The left side $V_1$ consists of $r$ disjoint triples $T_1,\dots,T_r$ of twins and $s$ special vertices $X=\{x_1,\ldots,x_s\}$, so that $V_1=T_1\cup\ldots\cup T_r\cup X$. The right side $V_2$ consists of $r$ disjoint reserved quadruples $Q_1,\dots,Q_r$, $s$ extra vertices $Y=\{y_1,\ldots,y_s\}$ and $s$ private pendants $Z=\{z_1,\ldots,z_s\}$, so that $V_2=Q_1\cup\ldots\cup Q_r\cup Y\cup Z$. We call the vertices in $V_1\setminus X$ \emph{left twins} and those in $V_2\setminus Z$ \emph{ordinary right vertices}.

For each $i\in[r]$, join each vertex of $T_i$ to all four vertices of its
reserved set $Q_i$. For each $j\in[s]$, join $x_j$ to its
pendant $z_j$ and to all ordinary right vertices. These edges
already make $G$ connected. The construction is illustrated
in Figure~\ref{fig:bipartite-lower-bound}.

Fix $0<\theta<1$ and $\varepsilon>0$. Choose an integer $d$ with
$2\le d\le r$. For each ordinary right vertex $v$, let $S_v$ be its
random set of additional triple indices and let $I_v$ be the full set
of indices of triples adjacent to $v$. If $v\in Q_i$, choose $S_v$
uniformly among the $(d-1)$-element subsets of $[r]\setminus\{i\}$
and set $I_v=\{i\}\cup S_v$. If $v\in Y$, choose $S_v$ uniformly among
the $d$-element subsets of $[r]$ and set $I_v=S_v$. Make these choices
independently across ordinary right vertices. Join each $v$ to all
three vertices of $T_i$ for each $i\in S_v$. Thus $|I_v|=d$ in both
cases.

We show that, for $d$ chosen in terms of $\theta,\varepsilon$
and all sufficiently large multiples $r$ of $155$, some outcome
satisfies both properties below.
\begin{enumerate}
\item Every two distinct triples $T_i,T_j$ have at most two common
ordinary right neighbours.
\item Every set of at least $\theta r$ triples misses at most
$\varepsilon r$ ordinary right vertices. Here a set misses a
right vertex if none of its triples is adjacent to that vertex.
\end{enumerate}

To prove property~1, fix distinct indices $i,j\in[r]$. For each ordinary right vertex $v$, let $p_v=\Pr(\{i,j\}\subseteq I_v)$ be the probability that $v$ is adjacent to both $T_i$ and $T_j$.
If $v\in Q_i\cup Q_j$, one of the two indices is already in $I_v$ by construction. The probability of sampling the other index in $d-1$ draws without replacement from $r-1$ indices is $p_v=(d-1)/(r-1)$.
If $v\in Q_k$ with $k\notin\{i,j\}$, both indices must be sampled in these $d-1$ draws, so $p_v=\frac{(d-1)(d-2)}{(r-1)(r-2)}$.
If $v\in Y$, both indices must be sampled in $d$ draws without replacement from $r$ indices, so $p_v=\frac{d(d-1)}{r(r-1)}$.
Set $\alpha:=4+\frac{12}{155}$. There are $8$ vertices of the first type, $4r-8$ of the second and $s$ of the third. Hence the expected number of common neighbours of $T_i$ and $T_j$ is
\[
\lambda:=\sum_{v\in V_2\setminus Z}p_v=8\frac{d-1}{r-1}+(4r-8)\frac{(d-1)(d-2)}{(r-1)(r-2)}+s\frac{d(d-1)}{r(r-1)}=\frac{\alpha d(d-1)}{r-1}.
\]
If the two triples have at least three common neighbours, then there exist distinct ordinary right vertices $u,v,w$ such that $\{i,j\}\subseteq I_u\cap I_v\cap I_w$. For any three fixed distinct vertices, this event has probability $p_up_vp_w$ by independence. Taking a union bound over unordered triples of distinct vertices and then enlarging the sum to include all ordered triples, even those with repetitions, gives
\[
\begin{aligned}
\Pr(T_i,T_j\text{ share at least three neighbours})
&\leq \sum_{\{u,v,w\}\subseteq V_2\setminus Z}p_up_vp_w\\
&\leq \sum_{(u,v,w)\in(V_2\setminus Z)^3}p_up_vp_w
=\left(\sum_{v\in V_2\setminus Z}p_v\right)^3=\lambda^3.
\end{aligned}
\]
A union bound over the $\binom r2$ pairs of triples shows that the
probability of a violation of property~1 is at most
\[
\binom r2\lambda^3=\frac{\alpha^3 d^3(d-1)^3 r}{2(r-1)^2}\in O(1/r).
\]
Thus, for fixed $d$, property~1 holds with probability tending to one as $r\to\infty$.

To prove property~2, fix a set $I\subseteq[r]$ of indices with $|I|\geq\theta r$. For each ordinary right vertex $v$, let $p_v^{\mathrm{miss}}=\Pr(I\cap I_v=\varnothing)$ be the probability that the triples indexed by $I$ miss $v$.
If $v\in Q_i$ for some $i\in I$, then $p_v^{\mathrm{miss}}=0$.
If $v\in Q_i$ for some $i\notin I$, expose the $d-1$ indices of $S_v$ one at a time in uniformly random order. Conditional on the first $\ell$ draws avoiding $I$, whenever this event has positive probability and $0\leq\ell<d-1$, the next draw avoids $I$ with probability
$1-\frac{|I|}{r-1-\ell}\leq1-\theta$.
Thus the probability that every draw avoids $I$ is at most $(1-\theta)^{d-1}$.
Similarly, for $v\in Y$ the conditional probability that the next draw avoids $I$ is
$1-\frac{|I|}{r-\ell}\leq1-\theta$ for $0\leq\ell<d$, whenever the conditioning event has positive probability. Hence $p_v^{\mathrm{miss}}\leq(1-\theta)^d$ in this case.
We conclude that $p_v^{\mathrm{miss}}\leq(1-\theta)^{d-1}$ for every ordinary right vertex $v$.

Set $t=\lfloor\varepsilon r\rfloor+1$. If $I$ misses more than $\varepsilon r$ ordinary right vertices, it misses some set $R$ of exactly $t$ such vertices. For a fixed pair $(I,R)$, independence across vertices in $R$ gives
\[
\Pr(I\text{ misses every }v\in R)
\le (1-\theta)^{(d-1)t}
\le (1-\theta)^{(d-1)\varepsilon r}.
\]
Let $N_R=4r+s=\alpha r$ be the number of ordinary right vertices. There are at most $2^r$ choices of $I$ and $\binom{N_R}{t}\leq 2^{N_R}=2^{\alpha r}$ choices of $R$, since the powers of two count all subsets regardless of size. Taking a union bound over these pairs and using $\ln(1-\theta)=-\ln(1/(1-\theta))$, we get
\[
\begin{aligned}
\Pr(\text{property 2 fails})
&\leq 2^{r+\alpha r}(1-\theta)^{(d-1)\varepsilon r}\\
&=\exp\!\left(
r\left[(1+\alpha)\ln 2
-\varepsilon(d-1)\ln\frac1{1-\theta}\right]\right).
\end{aligned}
\]
For example, choosing
\[
d=1+\left\lceil
\frac{(1+\alpha)\ln 2+1}
{\varepsilon\ln(1/(1-\theta))}
\right\rceil
\]
makes the failure probability at most $e^{-r}$.
The two estimates are for the same sampling procedure. For fixed
$\theta,\varepsilon$, first choose $d$ as above, and then let $r$
grow through multiples of $155$. The probability that at least one
property fails is at most the sum of an $O(1/r)$ term and $e^{-r}$.
For sufficiently large $r$ this sum is less than one, so we fix an
outcome satisfying both properties.

Let $\pi_{\mathrm{ref}}$ be the reference partition consisting of the $r$ coalitions $T_i\cup Q_i$ for $i\in[r]$, each inducing a $K_{3,4}$, and the $s$ stars $\{x_j,y_j,z_j\}$ for $j\in[s]$. Its welfare is $W^*=\frac{24r}{7}+\frac{4s}{3}$, so $\OPT(G)\ge W^*$.
Split each $T_i\cup Q_i$ into a $K_{2,3}$ and an edge, leaving each $\{x_j,y_j,z_j\}$ intact. The resulting partition $\pi_0$ has welfare $W_0=\frac{17r}{5}+\frac{4s}{3}$.
We claim that $\pi_0$ is Nash stable. Every left vertex has utility at least $1/2$ and every right vertex has utility at least $1/3$. The left and right side sizes of each coalition are $(2,3)$, $(1,1)$ or $(1,2)$. Thus no left vertex can obtain more than $1/2$ and no right vertex can obtain more than $1/3$ by joining another coalition.

We next bound the amount by which the welfare of any Nash-stable partition can exceed $W_0$. Fix a Nash-stable partition $\pi$ and write $W=\SW(\pi)$. Assign virtual utility $3/5$ to each left twin, $2/5$ to each ordinary right vertex, $14/15$ to each vertex in $X$ and $0$ to each vertex in $Z$. The sum of the virtual utilities is exactly $W_0$. For each $j\in[s]$, the pendant $z_j$ must be in the same coalition as $x_j$, since otherwise it could gain by joining its only neighbour.

For a fixed coalition $C\in\pi$, let $a,t,b$ denote the numbers of left twins, vertices in $X$ and ordinary right vertices in $C$, respectively. Then $|C|=a+b+2t$. Write $M$ for the number of missing edges among the $ab$ pairs formed by a left twin and an ordinary right vertex in $C$. Define the \emph{deficit} $D(C)$ as the total virtual utility of the vertices in $C$ minus their actual welfare. Thus
\[
D(C)=\frac35a+\frac25b+\frac{14}{15}t-W(C),
\qquad
W(C)=\frac{2((a+t)b+t-M)}{|C|}.
\]
Let $a_i=|C\cap T_i|$ be the number of left twins in $C$ from triple $T_i$, and define
\[
F(C)=\sum_{i\in [r]} f(a_i),\qquad
\textrm{with }(f(0),f(1),f(2),f(3)):=(0,1,3,4).
\]
Since $f(x)\geq x$ for $x\in\{0,1,2,3\}$, we have $F(C)\geq a$. Moreover, $\sum_{C\in\pi}F(C)\leq 4r$. Indeed, each triple contributes $f(3)=4$ if its vertices are together, $f(2)+f(1)=4$ if exactly two are together, and $3f(1)=3$ if they are in three distinct coalitions.

A coalition $C$ is \emph{ordinary} if $t=0$, equivalently, if $C\cap(X\cup Z)=\varnothing$. For $b\in\{4,5\}$, an \emph{ordinary $K_{3,b}$} is a coalition consisting of all three left twins of some $T_i$ and $b$ ordinary right vertices adjacent to all of $T_i$. These right vertices may be any common neighbours of $T_i$, including its reserved vertices.
The following lemma bounds the deficits of all coalitions in $\pi$.

\begin{lemma}\label{lem:deficits}
For every ordinary coalition $C$, we have $D(C)\geq 0$ unless $C$ is an ordinary $K_{3,4}$, in which case $D(C)=-1/35$.
For every non-ordinary coalition $C$, we have $D(C)\geq t/3$ except when $(a,t,b)$ is $(0,1,0)$, $(0,1,1)$ or $(0,1,2)$. In these three cases the deficits are $-1/15$, $0$ and $7/30$, respectively.
\end{lemma}
\begin{proof}
Fix a coalition $C\in\pi$ with parameters $a,t,b$.
Suppose $a_i,a_j\geq 1$ for some distinct $i,j\in[r]$, and choose $u\in C\cap T_i$ and $v\in C\cap T_j$. By property~1 of $G$, $u$ and $v$ have at most two common ordinary right neighbours. Each of the remaining ordinary right vertices in $C$ is missing at least one edge to $\{u,v\}$, so $M\geq\max\{0,b-2\}$.

We also claim that
\begin{equation}\label{eq:missing}
M\geq ab/25\qquad\text{if }b>a\geq 5.
\end{equation}
Suppose $b>a\geq 5$. For each ordinary right vertex $j\in C$, let $d_j$ be the number of its left twin neighbours in $C$. Let $e_C=\sum_{j\in (V_2\setminus Z)\cap C}d_j=ab-M$. By the Cauchy--Schwarz inequality,
\[
e_C^2=\left(\sum_{j\in (V_2\setminus Z)\cap C} d_j\right)^2\leq b\sum_{j\in (V_2\setminus Z)\cap C} d_j^2.
\]
Dividing by $b$ and subtracting $3e_C=3\sum_{j\in (V_2\setminus Z)\cap C} d_j$ from both sides gives
\[
\frac{e_C^2}{b}-3e_C\leq
\sum_{j\in (V_2\setminus Z)\cap C}(d_j^2-3d_j).
\]
Recall that $I_j$ contains the indices of all triples adjacent to $j$, including the reserved index $i$ if $j\in Q_i$. For each $i\in I_j$, exactly $a_i$ vertices of $T_i$ are neighbours of $j$ in $C$. Therefore $d_j=\sum_{i\in I_j}a_i$.
Expanding the square and using $a_i\leq 3$ for each $i\in[r]$ gives
\[
d_j^2-3d_j
=
\underbrace{\sum_{i\in I_j}a_i(a_i-3)}_{\le 0}
+
2\sum_{\substack{i<i'\\i,i'\in I_j}}a_i a_{i'}.
\]
Now sum over $j$. Fix $i,i'\in[r]$ with $i<i'$. The term $2a_i a_{i'}$ appears once for each ordinary right vertex in $C$ adjacent to both $T_i$ and $T_{i'}$. By property~1, there are at most two such vertices in the entire graph, hence at most two in $C$. Thus this pair contributes at most $4a_i a_{i'}$, and
\[
\sum_{j\in (V_2\setminus Z)\cap C}(d_j^2-3d_j)\leq 4\sum_{\substack{i<i'\\i,i'\in [r]}}a_i a_{i'}=2a^2-2\sum_{i\in [r]} a_i^2
\leq 2a^2,
\]
where the last equality comes from
\[
a^2=\left(\sum_{i\in [r]} a_i\right)^2=\sum_{i\in [r]} a_i^2+2\sum_{\substack{i<i'\\i,i'\in [r]}}a_i a_{i'}.
\]
Suppose, for a contradiction, that \eqref{eq:missing} fails. Then $e_C>24ab/25$. The function $g(x)=x^2/b-3x$ has derivative $2x/b-3$, which is positive on $[24ab/25,\infty)$ because $a\geq 5$ implies $24ab/25>3b/2$. Consequently,
\[
g(e_C)>g(24ab/25)=\frac{24ab}{25}\left(\frac{24a}{25}-3\right)>2a^2.
\]
For the last inequality, if $a=5$, then $b\geq 6$ by integrality, so $g(24ab/25)$ is at least $1296/25>50$. If $a\geq 6$, using $b\geq a$ gives a lower bound of $\frac{24}{25}(\frac{144}{25}-3)a^2>2a^2$. This contradicts $g(e_C)\leq 2a^2$, proving \eqref{eq:missing}.

For $t=0$, we have $|C|=a+b$. Multiplying the deficit by $5(a+b)$ gives
\begin{align}
5(a+b)D(C)
&=(a+b)(3a+2b)-10(ab-M)\notag\\
&=3a^2-5ab+2b^2+10M\notag\\
&=(a-b)(3a-2b)+10M.\label{eq:ordinary-deficit}
\end{align}
The product is negative exactly when $a<b<3a/2$. In that interval, $a-b<0$ and $3a-2b>0$. Below the interval both factors are non-negative, and above it both are non-positive. Thus we need only consider $a<b<3a/2$. Completing the square gives
\[
(a-b)(3a-2b)=2\left(b-\frac{5a}{4}\right)^2-\frac{a^2}{8}
\geq -\frac{a^2}{8}.
\]
If $a\geq 5$ and the product is negative, then $b>a$, so \eqref{eq:missing} gives
\[
10M\geq \frac{2ab}{5}>\frac{2a^2}{5}>\frac{a^2}{8}.
\]
If $a\leq 4$, the only integer pairs in the open interval $a<b<3a/2$ are $(3,4)$ and $(4,5)$. The product equals $-1$ and $-2$, respectively. If the left twins come from at least two triples, then $M\geq b-2$, so $10M$ offsets either value. If all left twins come from one triple, there are at most three of them, so only $(3,4)$ remains. Even one missing edge gives $5|C|D(C)\geq -1+10>0$. With $M=0$, $C$ is an ordinary $K_{3,4}$ and $D(C)=-1/35$.

For $t\geq 1$, set $P:=5|C|(D(C)-t/3)$. Since $5|C|>0$, it suffices to show that $P\geq 0$ outside the three stated exceptions. Using the deficit formula gives
\[
\begin{aligned}
P
&=(a+b+2t)(3a+2b+3t)-10((a+t)b+t-M)\\
&=3a^2-5ab+2b^2+9at-3bt+6t^2-10t+10M.
\end{aligned}
\]
Write
\[
P=
2\left(b-\frac{5a+3t}{4}\right)^2
+\underbrace{\frac{-a^2+42at+39t^2-80t}{8}}_{L(a,t)}
+10M.
\]
The first and last addends are both non-negative, so $P\geq L(a,t)$.

Assume first that $1\leq a\leq3$. The two partial derivatives of $L$ satisfy
\[
\frac{\partial L}{\partial a}=\frac{21t-a}{4}>0,
\qquad
\frac{\partial L}{\partial t}=\frac{21a+39t-40}{4}\geq 5.
\]
Thus $L(a,t)\geq L(1,1)=0$.

Next, consider $a=0$, in which case
$M=0$. For $t\geq 3$, we have $P\geq L(0,t)=\frac{t(39t-80)}8>0$.
For $t=2$, direct substitution gives $P=2(b-1)(b-2)$. This is negative only in the open interval $(1,2)$, which contains no integer.
For $t=1$, we have $P=2b^2-3b-4=b(2b-3)-4$. For $b\geq 3$, this is at least $3\cdot3-4=5$. For $b=0,1,2$, we get $P=-4,-5,-2$, respectively, which yield $D(C)=-1/15,0,7/30$, as claimed.

For $a\geq 4$, write $P=(a-b)(3a-2b)+3t(3a-b)+(6t^2-10t)+10M$. Observe that $6t^2-10t\geq -4$, because $6t^2-10t+4=(t-1)(6t-4)\geq 0$ for $t\geq 1$. Consider the following subcases.

If $b\leq a$, the first product is non-negative and $3t(3a-b)\geq 6at$. Hence $P\geq 6at-4>0$.

If $a<b\leq 3a$, the first product is at least $-a^2/8$ and $3t(3a-b)\geq 0$. Thus it suffices to show that $10M\geq a^2/8+4$. For $a\geq 5$, \eqref{eq:missing} gives $10M\geq 2ab/5>2a^2/5$, and $2a^2/5-a^2/8-4=11a^2/40-4>0$. For $a=4$, the left twins necessarily span at least two triples. Then $b\geq 5$ gives $10M\geq 10(b-2)\geq 30$, which exceeds $a^2/8+4=6$.

If $b>3a$, write $b=3a+j$ with $j>0$. The first and second products become $6a^2+7aj+2j^2$ and $-3jt$, respectively. Dropping $7aj+10M\geq 0$ gives
\[
  \begin{aligned}
  P&\ge6a^2+2j^2-3jt+6t^2-10t\\
   &=6a^2+2\left(j-\frac{3t}{4}\right)^2+\frac{39t^2}{8}-10t\\
   &\geq 6a^2+\frac{39t^2}{8}-10t\\
   &>0,
  \end{aligned}
  \]
where the last inequality follows from $6a^2\geq 96$ and the fact that $\frac{39t^2}{8}-10t$ is positive for $t\geq 3$ and equals $-41/8$ for $t=1$ and $-1/2$ for $t=2$.
\end{proof}

Call an ordinary right vertex \emph{high} if its utility is at least
$3/8$. Let $q(C)$ be the number of high right vertices in $C$.

\begin{lemma}\label{lem:capacity}
Let $\pi$ be a Nash-stable partition. For each coalition $C\in\pi$,
$q(C)\leq F(C)+t$, except when $C$ is an ordinary $K_{3,5}$ on
one triple. If $C$ contains left twins from at least two distinct
triples, then $q(C)\leq a+t$.
If $\{x_j,z_j\}\in\pi$ for some $j\in[s]$, every coalition satisfies
$b\leq a+2t+1$ and no ordinary $K_{3,5}$ occurs.
\end{lemma}

\begin{proof}
Suppose first that $C$ contains left twins from at least two distinct
triples. We prove the stronger bound $q(C)\leq a+t$, which implies
$q(C)\leq F(C)+t$ since $F(C)\geq a$. Suppose, to the contrary,
that $b\geq q(C)\geq a+t+1$. Every high right vertex has at least
$3(a+b+2t)/8$ neighbours in $C$, exactly $t$ of which belong to $X$.
It therefore has at least
\[
\frac{3(a+b+2t)}8-t\geq\frac{6a+t+3}{8}
\]
left twin neighbours in $C$.

If $2\leq a\leq 5$, the lower bound $(6a+t+3)/8$ is greater than
$a-1$. Thus every high right vertex is adjacent to all $a$ left twins.
Choose two of these twins from distinct triples. Every high right vertex
is adjacent to both and hence to all vertices of both triples.
Since $q(C)\geq a+t+1\geq 3$, the two triples have at least three
common ordinary right neighbours, contradicting property~1 of $G$.

If $a\geq 6$, list the $a$ left twins so that all vertices from the same
triple appear consecutively. Each group in the list has length at most
three. Pair the vertex in position $i$ with the vertex in position
$i+\lceil a/2\rceil$ for $1\leq i\leq\lfloor a/2\rfloor$. These pairs are
disjoint because their first endpoints lie in the first
$\lfloor a/2\rfloor$ positions and their second endpoints lie in the last
$\lfloor a/2\rfloor$ positions. Moreover, the endpoints of each pair are at
least three positions apart, since $a\geq 6$. As two vertices in a group
of length at most three can be at most two positions apart, every pair
uses vertices from different triples. We now bound the number of missing
edges between the $a$ left twins and the $q(C)$ high right vertices in two ways.
\begin{itemize}
\item \emph{From the left pairs.} By property~1, at most two high right
vertices are adjacent to both endpoints of a given pair. Thus at least
$q(C)-2$ high right vertices each contribute at least one missing edge to
that pair. The pairs are disjoint, so no missing edge is counted twice.
The total is at least $\lfloor a/2\rfloor(q(C)-2)$.
\item \emph{From the high right vertices.} Each high right vertex has at
least $(6a+t+3)/8$ left twin neighbours, so it is missing at most
\[
  a-\frac{6a+t+3}{8}
  =\frac a4-\frac{t+3}{8}
  \leq \frac a4-\frac38
\]
edges to left twins. The total is at most $q(C)(a/4-3/8)$.
\end{itemize}
Dividing the lower bound by $q(C)$ gives
\[
\frac{\lfloor a/2\rfloor(q(C)-2)}{q(C)}
\geq \frac{a-1}{2}\left(1-\frac{2}{a+1}\right)
=\frac{(a-1)^2}{2(a+1)}.
\]
Here we used $\lfloor a/2\rfloor\geq(a-1)/2$ and $q(C)\geq a+1$.
This lower bound strictly exceeds the upper bound per high right vertex, since
\[
\frac{(a-1)^2}{2(a+1)}
-\left(\frac a4-\frac38\right)
=\frac{2a^2-7a+7}{8(a+1)}>0.
\]
Indeed, $2a^2-7a+7=a(2a-7)+7>0$ for $a\geq 6$. This contradiction
proves the stronger bound.

Suppose now that at most one triple is represented in $C$. Then
$a\in\{0,1,2,3\}$ and $F(C)=f(a)$. If $q(C)>F(C)+t$, then
$b\geq q(C)\geq f(a)+t+1$. As before, each high right vertex has at least
\[
\frac{3(a+b+2t)}8-t\geq\frac{3a+3f(a)+t+3}{8}
\]
left twin neighbours in $C$. For $a=0,1,2,3$, the right-hand side equals
$(3+t)/8$, $(9+t)/8$, $(18+t)/8$ and $3+t/8$, respectively. It exceeds
$a$ in every case except $a=3$ and $t=0$. In that case,
$b\geq f(3)+1=5$. If $b\geq 6$, then $3(3+b)/8\geq 27/8>3$,
again a contradiction. Hence $b=5$. Since $4<q(C)\leq 5$, all five
right vertices are high. Each must see at least $3(3+5)/8=3$ left
twins, so each sees all three. This gives precisely the exceptional
ordinary $K_{3,5}$ on one triple.

Finally, suppose $C'=\{x_j,z_j\}\in\pi$ for some $j\in[s]$. The utility
of $x_j$ is $1/2$. In any other coalition $C$, the neighbours of $x_j$
are precisely the $b$ ordinary right vertices. Joining $C$ would give
$x_j$ utility $b/(a+b+2t+1)$, which exceeds $1/2$ exactly when
\[
2b>a+b+2t+1
\quad\Longleftrightarrow\quad
b>a+2t+1.
\]
Nash stability therefore gives $b\leq a+2t+1$ for every $C\neq C'$.
The same inequality holds for $C'$ because $b=0$ there. In particular,
an ordinary $K_{3,5}$ would offer $x_j$ utility $5/9>1/2$ and hence
cannot occur in $\pi$.
\end{proof}

\begin{proof}[Proof of \Cref{thm:lb-bipartite}]
Fix a Nash-stable partition $\pi$ of the graph $G$ constructed above.
Recall that $W=\SW(\pi)$ and $\sum_{C\in\pi}D(C)=W_0-W$.
Let $h$ be the number of ordinary $K_{3,4}$ coalitions in $\pi$.
We first show that the total deficit is at least $-h/35$.

If $\pi$ contains no coalition of the form $\{x_j,z_j\}$, the case
$(a,t,b)=(0,1,0)$ is excluded and Lemma~\ref{lem:deficits} already
gives the desired bound. To prove the bound in the remaining case,
suppose that such a pair is present. By Lemma~\ref{lem:capacity},
$b\leq a+2t+1$ for every $C\in\pi$. Under this assumption we show
that each coalition $C\in\pi$ satisfies
\begin{equation}\label{eq:small}
D(C)\geq \frac{b-F(C)-t}{15}
-\frac{\one_{\{C\text{ is an ordinary }K_{3,4}\}}}{35}.
\end{equation}

Assume $t\geq 1$. Since $F(C)\geq a$, we have
$b-F(C)-t\leq (a+2t+1)-a-t=t+1\leq 2t$. The indicator in
\eqref{eq:small} vanishes. Whenever Lemma~\ref{lem:deficits} gives
$D(C)\geq t/3$, we have
\[
D(C)\geq\frac t3\geq\frac{2t}{15}\geq\frac{b-F(C)-t}{15},
\]
proving \eqref{eq:small}. The three exceptions for $t\geq 1$
all have $a=0$ and $t=1$, so $F(C)=0$ and \eqref{eq:small}
simplifies to $D(C)\geq (b-1)/15$. For $b=0,1,2$, the respective
deficits are $-1/15$, $0$ and $7/30$, which meet the required
bounds $-1/15$, $0$ and $1/15$.

Assume now that $t=0$, so $b\leq a+1$. If $b-F(C)\leq 0$, the first
term on the right of \eqref{eq:small} is non-positive, so
Lemma~\ref{lem:deficits} already implies the desired inequality.
Indeed, it gives $D(C)\geq 0$ for ordinary coalitions other than
the exceptional $K_{3,4}$, for which $D(C)=-1/35$.
If $b-F(C)>0$, then $F(C)\geq a$ and integrality imply
\[
a+1\geq b\geq F(C)+1\geq a+1.
\]
Thus $b=a+1$ and $F(C)=a$. It remains to prove $D(C)\geq 1/15$.
\begin{itemize}
\item If $a=0$, then $b=1$ and $C$ consists of a single ordinary
right vertex. Its welfare is zero, so its deficit is its virtual
utility $2/5$.
\item If $a=1$, then $b=2$ and $|C|=3$. By
\eqref{eq:ordinary-deficit}, $15D(C)=1+10M\geq 1$, which yields
$D(C)\geq 1/15$.
\item If $a\geq 2$, the equality $F(C)=a$ means that no triple
contributes more than one vertex, since $f(2)>2$ and $f(3)>3$.
Thus $C$ contains left twins from distinct triples and
$M\geq b-2=a-1$. Applying \eqref{eq:ordinary-deficit} gives
\[
  5(a+b)D(C)
  =(a-b)(3a-2b)+10M
  \geq (-1)(a-2)+10(a-1)=9a-8.
\]
Since $a+b=2a+1$ and $3(9a-8)\geq 2a+1$ for $a\geq 2$, this
implies $D(C)\geq 1/15$.
\end{itemize}
Summing \eqref{eq:small} over $C\in\pi$ and using
$\sum_{C\in\pi}b=4r+s$, $\sum_{C\in\pi}F(C)\leq 4r$ and
$\sum_{C\in\pi}t=s$ gives
\[
\sum_{C\in\pi}D(C)\geq\frac{(4r+s)-4r-s}{15}-\frac h{35}
=-\frac h{35}.
\]
Thus the bound holds whether or not a pair $\{x_j,z_j\}$ is present.
In particular, if $h<\theta r$, then $W\leq W_0+\theta r/35$.

Suppose henceforth that $h\geq\theta r$. The $h$ ordinary $K_{3,4}$
coalitions contain $h$ distinct triples, since the coalitions are
disjoint. Let $I\subseteq [r]$ be the set of indices of these triples.
Let $L$ be the number of ordinary right vertices with utility below
$3/8$. No such vertex $v$ belongs to one of these coalitions, where a
right vertex earns $3/7$. If $v$ is adjacent to a triple $T_i$ with
$i\in I$, then it sees all three vertices of $T_i$. Joining the
corresponding $K_{3,4}$ coalition would give $v$ three neighbours in a
coalition of size eight, hence utility $3/8$, a strict improvement.
Thus the fixed set $I$ misses all $L$ of these vertices.
Since $|I|=h\geq\theta r$, property~2 gives $L\leq\varepsilon r$.

Let $\tau=31/84$. We now prove that $D(C)\geq\tau t$ for every
$C\in\pi$ with $t\geq 1$, except possibly for the six values of $(a,t,b)$ listed below.
\[
(0,1,0),(0,1,1),(0,1,2),\qquad
(0,2,1),(0,2,2),\qquad (1,1,2).
\]
Expanding the deficit gives
\[
15|C|(D(C)-\tau t)
=9a^2-15ab+6b^2+\frac{741}{28}at-\frac{267}{28}bt
 +\frac{237}{14}t^2-30t+30M.
\]
For $a\leq 5$, dropping $30M$ and minimizing over real $b$
gives the lower bound
\[
-\frac38 a^2+\frac{1629}{112}at+\kappa t^2-30t,\qquad
\kappa=\frac{237}{14}-\frac{(267/28)^2}{24}>13.
\]
For $a=0,t\geq 3$, this is at least $t(13t-30)>0$.
For $a=1,t\geq 2$, use $13t^2\geq 26t$ to obtain the positive
lower bound $-3/8+(1629/112-4)t$.
For $2\leq a\leq 5,t\geq 1$, use $13t^2\geq13t$ to obtain
$-75/8+(1629/56-17)t>0$.
For the three remaining pairs $(a,t)$, the table gives the
quadratic obtained by omitting $30M$ and multiplying by $28$.
Each quadratic is positive and increasing for $b\geq 3$,
so only $b=0,1,2$ need to be checked.
\begin{center}
\begin{tabular}{ccc}
\toprule
$(a,t)$ & Quadratic in $b$ & Non-negative integers $b$ giving a negative value\\
\midrule
$(0,1)$ & $168b^2-267b-366$ & $0,1,2$\\
$(0,2)$ & $168b^2-534b+216$ & $1,2$\\
$(1,1)$ & $168b^2-687b+627$ & $2$\\
\bottomrule
\end{tabular}
\end{center}

For $a\geq 6,b\geq 3$, the disjoint pairs from the proof of
Lemma~\ref{lem:capacity} give $M\geq (a-1)(b-2)/2$, now counting
missing edges to all $b$ ordinary right vertices. After substituting
this bound, minimizing over real $b$ gives
\[
15|C|(D(C)-\tau t)\geq
9a^2-30a+\frac{165}{8}
+\left(\frac{741}{28}a-30-\frac54\cdot\frac{267}{28}\right)t
+\kappa t^2>0,
\]
since all three coefficients of this quadratic in $t$ are positive
for $a\geq 6$. For $a\geq 6,b\leq 2$, both
$9a^2-15ab+6b^2\geq 0$ and
$(741a/28-267b/28-30)t+237t^2/14\geq 0$, completing the proof
of the bound.

Let $J_{35}$ be the number of ordinary $K_{3,5}$ coalitions on a
single triple. Each has deficit $1/20$. Define
\[
E=4r-\sum_{C\in\pi} F(C),\qquad
S_C=F(C)+t+\one_{\{C\text{ is an ordinary }K_{3,5}\}}-q(C),\qquad
S=\sum_{C\in\pi} S_C.
\]
The bound $\sum_{C\in\pi}F(C)\leq 4r$ gives $E\geq 0$, and
Lemma~\ref{lem:capacity} gives $S_C\geq 0$ for every $C\in\pi$.
Since $\sum_{C\in\pi}q(C)=4r+s-L$ and $\sum_{C\in\pi}t=s$,
we obtain
\begin{equation}\label{eq:slack}
E+S=4r+s+J_{35}-(4r+s-L)=J_{35}+L.
\end{equation}

We bound the total shortfall $\sum_{C\in\pi:\,t\geq 1}
\max\{0,\tau t-D(C)\}$ by considering the six exceptions above.
If $J_{35}>0$, Lemma~\ref{lem:capacity} excludes every coalition of
the form $\{x_j,z_j\}$. If $J_{35}=0$, the number of such coalitions
is at most $L$ by \eqref{eq:slack}, since each contributes one to $S$.
The other exceptions with $a=0,t=1$ contain ordinary right vertices
of utility $1/(b+2)<3/8$, so there are at most $L$ such coalitions.
Each of these three types has shortfall at most $\tau+1/15<1$
by Lemma~\ref{lem:deficits}. Together they have total shortfall at
most $2L$.

Let $B$ count the coalitions with $a=0,t=2,b\in\{1,2\}$.
Each has $D(C)=2/3$, hence shortfall $2\tau-2/3=1/14$.
For $b=1$ the ordinary right vertex earns $2/5$, while for $b=2$
both earn $1/3$. Thus $q(C)\leq 1$ and $S_C=2-q(C)\geq 1$.
The remaining exception has $a=t=1,b=2$. In this case
$D(C)=1/3+2M/5$, which is at least $\tau$ if an ordinary edge is
missing. With both ordinary edges present the shortfall is
$\tau-1/3=1/28$, and both ordinary right vertices are high.
Call such a coalition \emph{tight}. Let $T$ count tight coalitions
and let $U$ count the triples with at least one vertex in a tight
coalition. Then $T\leq 3U$. We next show that
\begin{equation}\label{eq:twin}
U+B\leq E+S.
\end{equation}

Consider a triple counted in $U$. If its three vertices occupy
distinct coalitions, it contributes $4-3f(1)=1$ to $E$.
Otherwise, since each tight coalition contains exactly one left
twin, the triple has one vertex in a tight coalition and its other
two vertices together in a coalition $C$. If $C$ contains left twins
from at least two distinct triples, Lemma~\ref{lem:capacity} gives
$q(C)\leq a+t$. Thus
$S_C\geq F(C)-a=\sum_{i\in[r]}(f(a_i)-a_i)$.
Each such twin pair in $C$ contributes $f(2)-2=1$ to this sum,
and all other terms are non-negative.

If the pair comprises all the left twins in $C$, then $a=2$ and
$F(C)=3$. Suppose $S_C=0$, so $q(C)=3+t$. A high right vertex has
at most $2+t$ neighbours in $C$, hence
$3(2+b+2t)/8\leq 2+t$. Consequently,
\[
3+t\leq b\leq (10+2t)/3.
\]
This forces either $t=0,b=3$ or $t=1,b=4$. In both cases all $b$
ordinary right vertices are high. They each need at least two
neighbours in the first case and three in the second, so they all
see both twins. Since the third twin has the same neighbours as
these two, it could leave its tight coalition, where it earns $2/5$,
and join $C$ for utility $3/6=1/2$ or $4/9$, respectively. Both
moves strictly improve its utility, contradicting Nash stability.
Thus $S_C\geq 1$. The coalitions counted in $B$ contain no left twins,
so their contributions to $S$ are disjoint from those used for $U$.
This proves \eqref{eq:twin}.

The total shortfall of the non-ordinary coalitions is therefore at most
\[
\begin{aligned}
2L+\frac{T+2B}{28}
&\leq 2L+\frac{3U+2B}{28}\\
&\leq 2L+\frac{U}{35}
        +\left(\frac1{35}+\frac1{20}\right)(U+B)\\
&\leq 2L+\frac{U}{35}
        +\left(\frac1{35}+\frac1{20}\right)(J_{35}+L).
\end{aligned}
\]
The second inequality uses $3/28=2/35+1/20$ and
$2/28\leq 1/35+1/20$. The last follows from
\eqref{eq:slack} and \eqref{eq:twin}. The ordinary coalitions
contribute total deficit at least $-h/35+J_{35}/20$.
Each of the $h+J_{35}$ bicliques uses its whole triple, so none of
these triples is counted in $U$ and $h+J_{35}+U\leq r$.
Summing gives
\[
\begin{aligned}
\sum_{C\in\pi}D(C)
&\geq \tau s-\frac h{35}+\frac{J_{35}}{20}
        -2L-\frac U{35}
        -\left(\frac1{35}+\frac1{20}\right)(J_{35}+L)\\
&=\tau s-\frac{h+U+J_{35}}{35}
   -\left(2+\frac1{35}+\frac1{20}\right)L\\
&\geq \tau s-\frac r{35}-3L.
\end{aligned}
\]
The choice $s=12r/155$ gives $\tau s=r/35$, so
$W\leq W_0+3L\leq W_0+3\varepsilon r$ when $h\geq\theta r$.
Combining the two cases yields
\[
 W_0\leq \max_{\pi\in\NE(G)}\SW(\pi)
 \leq W_0+r\max\{\theta/35,3\varepsilon\},
\]
where the lower bound follows from the Nash stability of $\pi_0$.

For each integer $\ell\geq 2$, set $\theta_\ell=\varepsilon_\ell=1/\ell$,
choose $d_\ell$ as above and then choose a sufficiently large multiple
$r_\ell$ of $155$ so that some realization $G_{r_\ell}$ satisfies both
properties. Choose the $r_\ell$ to be strictly increasing.
Along this sequence the maximum Nash-stable welfare is
$W_0+o(r_\ell)$. Since $\OPT(G_{r_\ell})\geq W^*$ by the reference
partition $\pi_{\mathrm{ref}}$, we obtain
\[
\liminf_{\ell\to\infty}\PoS(G_{r_\ell})
\geq
\frac{24/7+(4/3)(12/155)}{17/5+(4/3)(12/155)}
=\frac{3832}{3801}.
\qedhere
\]
\end{proof}

\section{Conclusions}
We have shown that the worst-case price of stability of simple
fractional hedonic games lies between $3832/3801$ and $120/119$ on
both bipartite and triangle-free graphs. The two bounds differ by less
than $2.5\times10^{-4}$. On general graphs, our construction gives a
linear lower bound and hence a worst-case price of stability of
$\Theta(n)$. We have also shown that weak acyclicity can fail even on
bipartite graphs.

Closing the gap for bipartite and triangle-free graphs remains open.
A broader direction is to identify other graph classes that guarantee
a constant price of stability and to determine when a welfare-maximizing
partition is itself Nash stable. Another question is how consent
requirements affect the welfare of the best stable partition. Under
contractual Nash stability, for example, a player can leave a coalition
only if no remaining member is made worse off.

\section*{AI Usage Disclosure}
The author used ChatGPT (OpenAI) to propose and explore mathematical constructions and proof strategies, assist with checking derivations, and improve the exposition and references. The author takes full responsibility for the mathematical results, proofs, citations, and final text.

\end{document}